\documentclass[aps,prb,reprint,superscriptaddress,amsmath,amssymb]{revtex4-2}

\usepackage{newtxtext}
\usepackage{bm}
\usepackage{graphicx}
\usepackage{capt-of}
\usepackage{booktabs}
\usepackage{siunitx}
\usepackage{tikz}
\usetikzlibrary{decorations.markings,shapes.geometric}
\usepackage[hidelinks]{hyperref}

\begin{document}
\setcounter{topnumber}{1}
\raggedbottom
\title{Self-Consistent Theory of Spin-Fluctuation-Mediated d-Wave Pairing and Pseudogap in the Quasi-Two-Dimensional Repulsive Hubbard Model}
\author{Dingli Yuan}
\affiliation{Hefei National Research Center for Physical Sciences at the Microscale and School of Physical Sciences, University of Science and Technology of China, Hefei, Anhui 230026, China}
\affiliation{Shanghai Research Center for Quantum Science and CAS Center for Excellence in Quantum Information and Quantum Physics, University of Science and Technology of China, Shanghai 201315, China}
\affiliation{Hefei National Laboratory, University of Science and Technology of China, Hefei 230088, China}

\author{Pengyi Chen}
\affiliation{Hefei National Research Center for Physical Sciences at the Microscale and School of Physical Sciences, University of Science and Technology of China, Hefei, Anhui 230026, China}
\affiliation{Shanghai Research Center for Quantum Science and CAS Center for Excellence in Quantum Information and Quantum Physics, University of Science and Technology of China, Shanghai 201315, China}
\affiliation{Hefei National Laboratory, University of Science and Technology of China, Hefei 230088, China}

\author{Kaichao Zhang}
\affiliation{School of Emerging Technology, University of Science and Technology of China, Hefei, Anhui 230026, China}
\affiliation{Shanghai Research Center for Quantum Science and CAS Center for Excellence in Quantum Information and Quantum Physics, University of Science and Technology of China, Shanghai 201315, China}
\affiliation{Hefei National Laboratory, University of Science and Technology of China, Hefei 230088, China}

\author{Junru Wu}
\affiliation{Hefei National Research Center for Physical Sciences at the Microscale and School of Physical Sciences, University of Science and Technology of China, Hefei, Anhui 230026, China}
\affiliation{Shanghai Research Center for Quantum Science and CAS Center for Excellence in Quantum Information and Quantum Physics, University of Science and Technology of China, Shanghai 201315, China}
\affiliation{Hefei National Laboratory, University of Science and Technology of China, Hefei 230088, China}

\author{Chuping Li}
\affiliation{Hefei National Research Center for Physical Sciences at the Microscale and School of Physical Sciences, University of Science and Technology of China, Hefei, Anhui 230026, China}
\affiliation{Shanghai Research Center for Quantum Science and CAS Center for Excellence in Quantum Information and Quantum Physics, University of Science and Technology of China, Shanghai 201315, China}
\affiliation{Hefei National Laboratory, University of Science and Technology of China, Hefei 230088, China}

\author{Yuxuan Wu}
\affiliation{Hefei National Research Center for Physical Sciences at the Microscale and School of Physical Sciences, University of Science and Technology of China, Hefei, Anhui 230026, China}
\affiliation{Shanghai Research Center for Quantum Science and CAS Center for Excellence in Quantum Information and Quantum Physics, University of Science and Technology of China, Shanghai 201315, China}
\affiliation{Hefei National Laboratory, University of Science and Technology of China, Hefei 230088, China}

\author{Lin Sun}
\affiliation{Hefei National Laboratory, University of Science and Technology of China, Hefei 230088, China}
\affiliation{Shanghai Research Center for Quantum Science and CAS Center for Excellence in Quantum Information and Quantum Physics, University of Science and Technology of China, Shanghai 201315, China}

\author{Zhiqiang Wang}
\affiliation{Hefei National Research Center for Physical Sciences at the Microscale and School of Physical Sciences, University of Science and Technology of China, Hefei, Anhui 230026, China}
\affiliation{Shanghai Research Center for Quantum Science and CAS Center for Excellence in Quantum Information and Quantum Physics, University of Science and Technology of China, Shanghai 201315, China}
\affiliation{Hefei National Laboratory, University of Science and Technology of China, Hefei 230088, China}

\author{Qijin Chen}
\email[Corresponding author: ]{qjc@ustc.edu.cn}
\affiliation{Hefei National Research Center for Physical Sciences at the Microscale and School of Physical Sciences, University of Science and Technology of China, Hefei, Anhui 230026, China}
\affiliation{Shanghai Research Center for Quantum Science and CAS Center for Excellence in Quantum Information and Quantum Physics, University of Science and Technology of China, Shanghai 201315, China}
\affiliation{Hefei National Laboratory, University of Science and Technology of China, Hefei 230088, China}
\date{December 20, 2026}

\begin{abstract}
We investigate the interplay between spin-fluctuation-mediated pairing
and the pseudogap in the quasi-two-dimensional repulsive Hubbard model.
A static particle-hole-induced interaction is combined with a
pairing-fluctuation theory in which noncondensed pairs modify the
fermionic spectrum and feed back on the effective interaction.
A symmetry-adapted partial-wave expansion determines the momentum
dependence of the gap self-consistently with its amplitude and the
chemical potential. The pair-propagator spectra identify a leading
$B_1$ instability.
Near half filling, the transition temperature
exhibits a dome-like dependence on the on-site repulsion, with the domes
shifting toward weaker coupling as half filling is approached.
The gap retains $B_1$ symmetry and diagonal nodes, with appreciable
higher-harmonic contributions on the weak-coupling side near half filling.
These results show how an electronically generated pairing interaction
and its spectral feedback jointly determine the
superconducting transition and gap structure.
\end{abstract}
\maketitle

\section{Introduction}

Understanding how electronic correlations in doped antiferromagnetic
parent compounds give rise to high-temperature superconductivity in the
copper oxides remains a central challenge in correlated-electron physics
\cite{Bednorz1986Discovery,Keimer2015QuantumMatter,Lee2006DopedMott}.
Phase-sensitive experiments establish a predominantly $d_{x^2-y^2}$
pairing symmetry
\cite{Wollman1993PhaseTest,Tsuei1994Tricrystal,Tsuei2000Pairing}.
Together with the proximity of superconductivity to antiferromagnetism,
this has motivated a pairing mechanism based on spin fluctuations
\cite{Moriya1990AFM,Scalapino2012CommonThread}.
The repulsive Hubbard model provides a minimal setting in which both
phenomena originate from the same electronic interaction
\cite{Hubbard1963Correlations,Arovas2022Hubbard}. Early studies
identified a $d$-wave pairing instability near a spin-density-wave
instability \cite{Scalapino1986SDW,Scalapino1987FermiSurface}, and subsequent
analytical and numerical work established the importance of
antiferromagnetic correlations for the pairing interaction
\cite{Monthoux1991Antiferromagnetic,Maier2005Superconductivity,Maier2006PairingStructure}.
An interaction concentrated near the antiferromagnetic wave vector favors
a gap that changes sign between the connected momentum regions.
Magnetic correlations and Cooper pairing involve the same electronic
degrees of freedom, linking the pairing interaction to the electronic
spectrum on which it acts \cite{Scalapino2012CommonThread}.

The pseudogap is a central manifestation of the unconventional electronic
state in the cuprates. A depletion of low-energy excitations persists above
$T_c$ and appears in magnetic response, transport, and single-particle
spectroscopy \cite{Timusk1999Pseudogap,Keimer2015QuantumMatter}.
Early NMR measurements revealed a suppression of the spin response
\cite{Alloul1989NMR}, while ARPES subsequently resolved a normal-state
excitation gap in underdoped compounds
\cite{Ding1996Pseudogap,Loeser1996NormalGap}.
Its pronounced momentum and doping dependence indicates that the normal
state from which superconductivity develops differs substantially from a
weakly interacting metal \cite{Norman1998FermiArcs,Tanaka2006DistinctGaps}.
The microscopic origin of the pseudogap remains debated
\cite{Norman2005FriendFoe}. Proposed explanations include pairing
correlations and spin-singlet correlations in doped Mott insulators
\cite{Chen2005Crossover,Anderson1987RVB}, as well as short-range
antiferromagnetism and competing or intertwined orders
\cite{Vilk1997Pseudogap,Fradkin2015Intertwined}.
Cluster calculations also find pseudogap behavior closely connected
to Mott physics, with a nontrivial relation to superconductivity
\cite{Sordi2012StrongCoupling,Gull2013Superconductivity}.
Within this broader problem, pairing fluctuations provide a mechanism by
which superconducting correlations modify the fermionic spectrum before
long-range order is established. The distinction between pair formation
and phase coherence is supported by the small superfluid stiffness
\cite{Emery1995PhaseFluctuations} and by measurements of high-frequency
conductivity, the Nernst response, and diamagnetism above $T_c$
\cite{Corson1999PhaseCoherence,Wang2006Nernst,Li2010Diamagnetism}.
Spectroscopy and high-field transport further distinguish the onset of
superconducting correlations from the higher pseudogap temperature
\cite{Kondo2011PairFormation,Rullier2011Fluctuations}.
These observations motivate examining the contribution of noncondensed
pairs to the electronic spectrum and its relationship to superconductivity.

A framework for addressing this effect emerges from the
Bardeen--Cooper--Schrieffer to Bose--Einstein condensation (BCS--BEC)
crossover. In weak-coupling BCS theory, pair formation and condensation
occur at the same temperature. With increasing attraction, these scales
can separate, and finite-momentum pairs become important for the normal-state
spectrum and for the transition
\cite{Nozieres1985Crossover,SaDeMelo1993Crossover,Strinati2018Crossover}.
The short coherence length of the cuprates has motivated extending this
description beyond conventional weak-coupling superconductors
\cite{Chen2005Crossover,Randeria2014Crossover,Chen2024CrossoverReview}.
In pairing-fluctuation theories, scattering from noncondensed pairs
generates a fermionic self-energy and can produce a pseudogap; the
excitation gap, chemical potential, and transition temperature are then
determined together with the dispersion and thermal population of the
pairs \cite{Chen1998Pairing,Chen1999Lattice,Perali2002Pseudogap}.
This distinction between pairing and condensation has an important lattice
consequence. Stronger attraction can increase the excitation gap while
reducing pair mobility and hence lowering $T_c$. For $d$-wave pairing on a
lattice, calculations find that superconductivity can disappear
before a bosonic regime is reached \cite{Chen1999Lattice}.
Pairing-fluctuation effects can therefore be substantial without requiring
a transition to tightly bound molecular pairs.

The role of the particle-hole channel is already evident in attractive Fermi systems,
where induced interactions screen the attraction in the weak-coupling
limit \cite{Gorkov1961Induced,Heiselberg2000Induced}.
Away from this limit, the pairing gap changes the particle-hole
response, so the correction cannot generally be represented by a fixed
reduction of the coupling \cite{Chen2016ParticleHole}.
In the repulsive model, particle-hole fluctuations instead provide the
momentum-dependent interaction that supports sign-changing pairing
\cite{Scalapino2012CommonThread}.
The fluctuation-exchange (FLEX) approximation treats the feedback of
spin and charge fluctuations on the fermionic self-energy
self-consistently: the renormalized propagators in turn determine the
susceptibilities and the pairing interaction
\cite{Bickers1989Conserving,Bickers1989Formalism}.
Near antiferromagnetism, the spin-fluctuation contribution to this
self-energy is particularly important. Noncondensed Cooper pairs provide
an additional contribution that modifies both the electronic spectrum
and the magnetic response. Calculations combining spin-fluctuation-mediated
pairing with superconducting fluctuations have demonstrated pseudogap
formation and a substantial reduction of $T_c$ relative to the underlying
mean-field calculation \cite{Yanase2001Pseudogap}.
These results motivate treating the induced interaction and the pairing
self-energy as mutually dependent quantities when determining the
superconducting transition.

This interplay is also sensitive to the momentum structure of pairing.
An irreducible representation specifies the transformation properties of
the gap but does not fix its shape: higher harmonics within the same
representation can change the nodal and antinodal profiles
\cite{Mesot1999GapAnisotropy}.
As the interaction strength and density vary, the momentum dependence of
the induced interaction can redistribute these harmonics. Determining
the gap shape together with its amplitude is therefore necessary to
evaluate its feedback on the particle-hole and pairing responses.

In this work, we investigate this coupled problem for the
quasi-two-dimensional repulsive Hubbard model using a static
particle-hole-induced interaction and a self-consistent
pairing-fluctuation description. A symmetry-adapted partial-wave expansion
retains the momentum structure of the interaction and allows harmonics
within each representation to mix. The critical eigenmode of the matrix
$T$-matrix determines the gap profile, while the Thouless criterion,
particle-number equation, and pseudogap equation determine the transition.
We find a leading $B_1$ instability and a dome-like dependence of $T_c$ on
the repulsion. We examine how these transition curves evolve with density,
how their suppression is related to the pseudogap, and how the gap profile
changes within the same pairing representation. Together, these results
characterize the competition between an electronically generated pairing
interaction and the fluctuation feedback that accompanies stronger
pairing.

\section{Theory}

\subsection{Pairing-fluctuation theory}

We adopt the $GG_0$ pairing-fluctuation framework, which incorporates
finite-momentum pairs and their contribution to the fermionic excitation
gap beyond BCS mean-field theory
\cite{Kadanoff1961Hydrodynamics,Chen1998Pairing,Chen1999Lattice,Chen2005Crossover}.
For the quasi-two-dimensional lattice with nearest-neighbor hopping, we use
the dispersion
\begin{equation}
  \xi_{\mathbf{k}}
  =2t(2-\cos k_x-\cos k_y)
   +2t_z(1-\cos k_z)-\mu,
\end{equation}
where $t$ and $t_z$ are the in-plane and interlayer hopping amplitudes,
respectively. The calculations considered here use $t_z/t=0.01$. The bare
and dressed Green's functions are
\begin{equation}
  G_0(K)=\frac{1}{i\omega_n-\xi_{\mathbf{k}}},
  \;
  G^{-1}(K)=G_0^{-1}(K)-\Sigma(K).
\end{equation}
The gap is written as $\Delta_{\mathbf{k}}=\Delta\varphi_{\mathbf{k}}$,
where $\varphi_{\mathbf{k}}$ is the form factor specifying the pairing symmetry.
Momentum sums include Brillouin-zone averages, and frequency sums include
the Matsubara factors.

In the $GG_0$ pairing-fluctuation approximation, the particle-particle
susceptibility is \cite{Chen1998Pairing,Chen1999Lattice}
\begin{equation}
  \chi_{pp}(Q)=\sum_K\varphi_{\mathbf{k}-\mathbf{q}/2}^2
    G(K)G_0(Q-K).
\end{equation}
For a separable attractive interaction $V_{\mathbf{k}\mathbf{k}'}
=U\varphi_{\mathbf{k}}\varphi_{\mathbf{k}'}$ with $U<0$, the full pair
scattering matrix is
\begin{equation}
  \begin{aligned}
    \mathcal{T}_{pp}(K,K';Q)
      &=\varphi_{\mathbf{k}-\mathbf{q}/2}\,t_{pp}(Q)\,
        \varphi_{\mathbf{k}'-\mathbf{q}/2},\\
    t_{pp}(Q)&=\frac{U}{1+U\chi_{pp}(Q)}.
  \end{aligned}
\end{equation}
The Thouless criterion at the transition is \cite{Thouless1960Pairing}
\begin{equation}
  t_{pp}^{-1}(0)=0
  \quad\Longleftrightarrow\quad
  U^{-1}+\chi_{pp}(0)=0.
\end{equation}
Near the transition, the inverse $T$ matrix takes the low-energy form
\cite{Chen1999Lattice,Chen2005Crossover}
\begin{equation}
  t_{pp}^{-1}(Q)
    \simeq a_0\bigl(i\Omega_m-\Omega_{\mathbf q}\bigr).
\end{equation}
Here $a_0$ is the coefficient of the linear frequency term in the low-energy
expansion of the inverse $T$ matrix.
We represent the pair dispersion by the periodic lattice form
\begin{equation}
  \Omega_{\mathbf{q}}
  =2b_{xy}(2-\cos q_x-\cos q_y)+2b_z(1-\cos q_z)-\mu_{\rm pair},
  \label{eq:lattice-pair-dispersion}
\end{equation}
where $b_{xy}$ and $b_z$ are the in-plane and out-of-plane pair-dispersion
coefficients, fixed by the small-momentum curvature.
$\mu_{\rm pair}$ is the pair chemical potential. It vanishes throughout
the condensed phase and at the transition, $\mu_{\rm pair}=0$ for
$T\leq T_c$, whereas $\mu_{\rm pair}<0$ in the noncondensed paired state
above $T_c$.
A negative pair chemical potential gives the pair mode a finite
zero-momentum energy, $\Omega_{\mathbf 0}=-\mu_{\rm pair}$.

Finite-momentum pairs contribute to the fermionic self-energy through
\begin{equation}
  \Sigma_{\rm pg}(K)
    =\sum_{Q\ne 0} t_{pp}(Q)\,\varphi_{\mathbf{k}-\mathbf{q}/2}^{2}
      G_0(Q-K),
\end{equation}
where the zero-momentum term is excluded because it belongs to the
condensate contribution. The pseudogap approximation is based on the
low-energy structure of this expression: as condensation is approached,
the pair propagator is
strongly concentrated near $Q=0$. For these dominant pair fluctuations,
$G_0(Q-K)$ and the form factor vary slowly with $Q$, so they can be
approximated by their values at $Q=0$. The resulting self-energy has the same
momentum and frequency dependence as a BCS gap self-energy, even though it is
generated by incoherent, finite-momentum pairs rather than a condensate. This
motivates defining $\Delta_{\rm pg}^{2}$ as the coefficient of that
BCS-like term, rather than as an independent order parameter.
The pseudogap thus characterizes pairing correlations in the absence of
condensate coherence \cite{Chen2005Crossover,Chen2016ParticleHole}.

Within the small-$Q$ approximation, the pseudogap and condensate contributions are
therefore approximated by
\begin{equation}
  \begin{aligned}
    \Sigma_{\rm pg}(K)
      &\simeq-\Delta_{\rm pg}^{2}\varphi_{\mathbf{k}}^2G_0(-K),\\
    \Sigma_{\rm sc}(K)
      &=-\Delta_{\rm sc}^{2}\varphi_{\mathbf{k}}^2G_0(-K),
  \end{aligned}
\end{equation}
with $\Delta_{\rm pg}^{2}=-\sum_{Q\ne0}t_{pp}(Q)$ in this convention. To
evaluate this quantity, the inverse pair propagator is expanded at small
bosonic frequency and momentum. Its low-energy pole defines a dispersing
pair mode; summing the thermally occupied noncondensed modes then gives the
pseudogap equation. At the linear-frequency level, the resulting pole
approximation gives
\begin{equation}
  \Delta_{\rm pg}^{2}
    =\frac{1}{a_0}\int_{\rm BZ}\frac{d^3q}{(2\pi)^3}\,
      n_B(\Omega_{\mathbf{q}}),
\;
  n_B(x)=\frac{1}{e^{x/T}-1}.
\end{equation}
Thus $\Delta_{\rm pg}^{2}$ measures the integrated thermal population of
low-energy, noncondensed pairs, with $a_0$ setting the pair spectral weight.
It vanishes with their thermal population and is distinct from the condensate
amplitude $\Delta_{\rm sc}$. At the superconducting transition,
$\Delta_{\rm sc}=0$, and any finite fermionic excitation gap is therefore
attributed to noncondensed pairs. These steps are an approximation controlled by the
dominance of small-$Q$ pair fluctuations. A finite pseudogap reflects
noncondensed pairing correlations and does not imply long-range phase
coherence. The number
equation is
\begin{equation}
  n=2\sum_K G(K).
\end{equation}
The Thouless criterion, number equation, and pseudogap equation
form a closed set that determines $T_c$, $\mu$, and $\Delta_{\rm pg}$ at
fixed interaction strength and density. By distinguishing pair formation
from condensation, this formulation allows a finite excitation gap without
long-range phase coherence. The transition is
therefore constrained not only by the tendency to form pairs, but also by
their thermal occupation and mobility, encoded in the pair dispersion.

\subsection{Antiferromagnetic fluctuations as pairing glue}

\begin{figure}[tbp]
  \centering
  \begin{tikzpicture}[
  x=1.05cm,y=0.95cm,
  propagator/.style={line width=0.65pt},
  fermion/.style={propagator,postaction={decorate},
    decoration={markings,mark=at position #1 with {\arrow{>}}}},
  fermion/.default=0.55,
  interaction/.style={line width=0.65pt,dashed},
  every node/.style={font=\footnotesize}
]
  \path[use as bounding box] (-0.6,-3.65) rectangle (6.3,1.3);

  \node at (-0.4,0) {(a)};
  \foreach \offset/\rungs in {0/2,3/3} {
    \begin{scope}[shift={(\offset,0)}]
      \draw[fermion=0.5] (0,-0.9) -- (0,-0.4);
      \draw[propagator] (0,-0.4) -- (0,0.4);
      \draw[fermion=0.5] (0,0.4) -- (0,0.9);
      \draw[propagator] (0.9,0.4) -- (0.9,-0.4);
      \draw[fermion=0.2] (1.65,-0.9) -- (0.9,0.4);
      \draw[fermion=0.8,preaction={draw=white,line width=2.2pt}]
        (0.9,-0.4) -- (1.65,0.9);
      \draw[interaction] (0,-0.4) -- (0.9,-0.4);
      \draw[interaction] (0,0.4) -- (0.9,0.4);
      \ifnum\rungs=3
        \draw[interaction] (0,0) -- (0.9,0);
      \fi
      \node[above] at (0,0.92) {$\mathbf{k}'$};
      \node[above] at (1.65,0.92) {$-\mathbf{k}'$};
      \node[below] at (0,-0.92) {$\mathbf{k}$};
      \node[below] at (1.65,-0.92) {$-\mathbf{k}$};
    \end{scope}
  }
  \node at (2.5,0) {$+$};
  \node at (5.6,0) {$+\;\cdots$};

  \begin{scope}[shift={(0,-2.4)}]
    \pgfmathsetmacro{\leftbubble}{21pt/(1.05cm)}
    \pgfmathsetmacro{\rightbubble}{\leftbubble+1+33pt/(1.05cm)}
    \pgfmathsetmacro{\rightleg}{\rightbubble+1+\leftbubble}
    \node at (-0.4,0) {(b)};
    \draw[fermion=0.5] (0,-0.7) -- (0,0);
    \draw[fermion=0.5] (0,0) -- (0,0.7);
    \draw[fermion=0.5] (\rightleg,-0.7) -- (\rightleg,0);
    \draw[fermion=0.5] (\rightleg,0) -- (\rightleg,0.7);
    \draw[interaction] (0,0) -- (\leftbubble,0);
    \draw[interaction] (\leftbubble+1,0) -- (\rightbubble,0);
    \draw[interaction] (\rightbubble+1,0) -- (\rightleg,0);
    \foreach \xx in {\leftbubble,\rightbubble} {
      \draw[fermion] (\xx,0)
        .. controls +(0.2,0.5) and +(-0.2,0.5) .. +(1,0);
      \draw[fermion] (\xx+1,0)
        .. controls +(-0.2,-0.5) and +(0.2,-0.5) .. +(-1,0);
    }
    \node[above] at (0,0.72) {$\mathbf{k}'$};
    \node[above] at (\rightleg,0.72) {$-\mathbf{k}'$};
    \node[below] at (0,-0.72) {$\mathbf{k}$};
    \node[below] at (\rightleg,-0.72) {$-\mathbf{k}$};
    \node at (\rightleg+0.8,0) {$+\;\cdots$};
  \end{scope}
\end{tikzpicture}
  \caption{Particle-hole contributions to opposite-spin Cooper-pair
  scattering, following the diagram classes of
  Ref.~\onlinecite{Scalapino1986SDW}. Solid lines denote fermion
  propagators, with spin labels suppressed, and dashed lines the local
  repulsion $U$. (a) Crossed
  particle-hole ladder with transfer $\mathbf{k}+\mathbf{k}'$.
  (b) Even-bubble screening with transfer $\mathbf{k}-\mathbf{k}'$;
  the leading two-bubble term is shown.}
  \label{fig:afm-glue}
\end{figure}
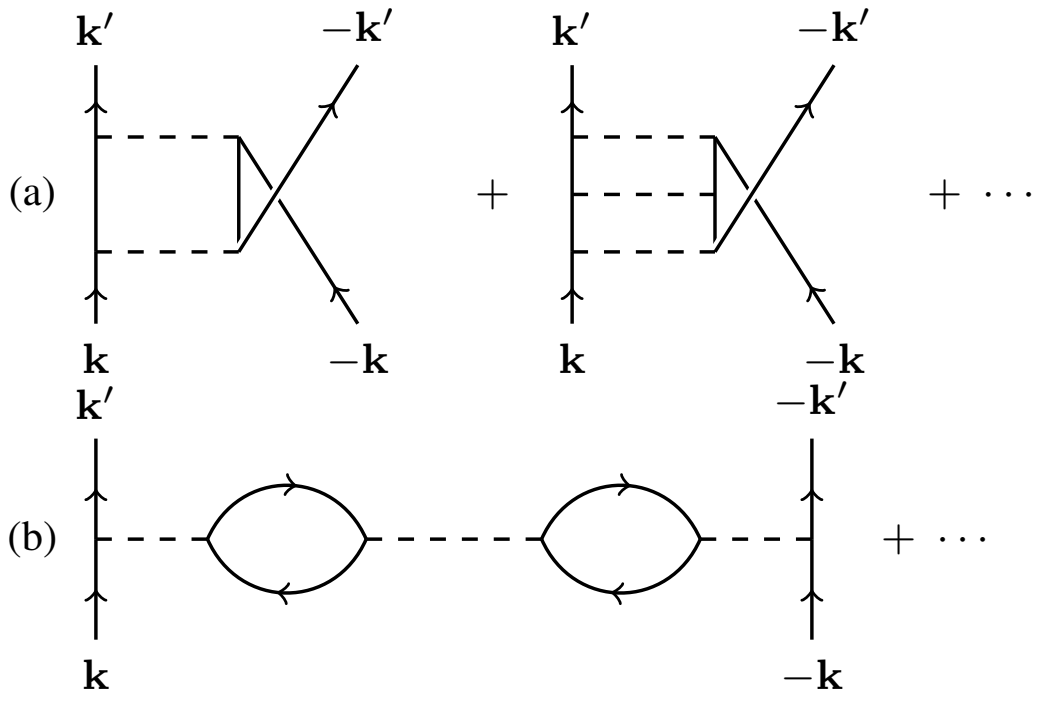

We now consider the repulsive Hubbard model,
\begin{equation}
  H=\sum_{\mathbf k,\sigma}\xi_{\mathbf k}
       c^\dagger_{\mathbf k\sigma}c_{\mathbf k\sigma}
    +U\sum_i n_{i\uparrow}n_{i\downarrow},\; U>0.
\end{equation}
The on-site repulsion generates antiferromagnetic correlations.
Exchange of these spin fluctuations can
produce a momentum-dependent interaction favorable to nonlocal,
sign-changing pairs \cite{Scalapino1986SDW,Scalapino1987FermiSurface}.
These correlations provide a microscopic basis for spin-fluctuation-mediated
pairing \cite{Scalapino2012CommonThread,Moriya2006SpinFluctuations}.
Figure~\ref{fig:afm-glue} shows the particle-hole diagram classes underlying
this induced interaction: a crossed particle-hole ladder and an even-bubble
screening series \cite{Scalapino1986SDW}. Summing these diagrammatic series
gives the induced pairing interaction.

For bare fermion lines, define the static Lindhard response by
$\chi_0(\mathbf p)=-\sum_K G_0(K)G_0(K-P)$ at $P=(\mathbf p,0)$.
The two series give the induced singlet interaction
\begin{equation}
  \begin{aligned}
    V_s^{\rm ind}(\mathbf k,\mathbf k')
      &=\frac{U^2\chi_0(\mathbf k+\mathbf k')}
              {1-U\chi_0(\mathbf k+\mathbf k')}\\
      &\quad+\frac{U^3\chi_0^2(\mathbf k-\mathbf k')}
              {1-U^2\chi_0^2(\mathbf k-\mathbf k')}.
  \end{aligned}
  \label{eq:bare-induced-interaction}
\end{equation}
The momentum-independent bare term $U$ is added to this induced vertex
when forming the full pairing interaction. Near an antiferromagnetic
instability, the denominator $1-U\chi_0$ becomes small around the in-plane
wave vector $\mathbf Q_{\rm AF}=(\pi,\pi)$ of the square lattice,
enhancing the spin response and the induced interaction. The associated
pair scattering is therefore strongly momentum selective. Calculations for
nearly antiferromagnetic two-dimensional metals demonstrate how this
interaction can favor $d_{x^2-y^2}$ pairing
\cite{Monthoux1991Antiferromagnetic}. Complementary dynamical-cluster
calculations of the two-dimensional Hubbard model resolve the irreducible
pairing vertex into exchange channels and find a dominant magnetic,
spin-$1$ contribution in the regime studied
\cite{Maier2006PairingStructure}.

The role of this momentum structure can be understood from the linearized
singlet pairing equation,
\begin{equation}
  \begin{aligned}
    \lambda(T)\Phi(K)
      &=-\sum_{K'} V_s(K,K')\,G_N(K')G_N(-K')\Phi(K'),
  \end{aligned}
\end{equation}
where $V_s$ is the singlet pairing interaction, $G_N$ is the normal-state
propagator, and $\Phi$ is the pairing eigenfunction. A pairing instability
occurs when the leading eigenvalue reaches unity. For repulsive scattering
concentrated near $\mathbf Q_{\rm AF}$, the minus sign favors a gap that
reverses sign between the connected momenta
\cite{Scalapino2012CommonThread}. The square-lattice form factor
\begin{equation}
  \varphi_{\mathbf k}=\cos k_x-\cos k_y,
  \;
  \varphi_{\mathbf k+\mathbf Q_{\rm AF}}=-\varphi_{\mathbf k}
\end{equation}
satisfies this condition. Pairing thus does not require the interaction to
be attractive at every momentum transfer; it requires an attractive
projection onto the appropriate sign-changing channel.
The antiferromagnetic fluctuations act as pairing glue through this
combination of an enhanced large-momentum-transfer interaction and the
sign structure of the gap, rather than through a momentum-independent
attraction \cite{Scalapino2012CommonThread}.

\subsection{Combining the induced interaction with pairing fluctuations}

\begin{figure}[tbp]
  \centering
  \begin{tikzpicture}[
  x=1cm,y=1cm,
  fermion/.style={line width=0.55pt,postaction={decorate},
    decoration={markings,mark=at position 0.52 with {\arrow{>}}}},
  dressed/.style={fermion,line width=1.25pt},
  effective/.style={ellipse,draw=black!80,line width=0.65pt,fill=black!8,
    minimum width=0.88cm,minimum height=1.22cm,inner sep=1pt},
  fullpair/.style={effective,fill=black!24},
  every node/.style={font=\footnotesize,inner sep=2pt}
]
  \path[use as bounding box] (-0.08,-0.94) rectangle (7.45,0.94);

  \node[fullpair] at (1.05,0) {$\mathcal T_{pp}$};
  \node[effective] at (3.25,0) {$U_{\rm eff}$};
  \node[effective] at (5.45,0) {$U_{\rm eff}$};
  \node[fullpair] at (6.65,0) {$\mathcal T_{pp}$};
  \node at (2.15,0) {$=$};
  \node at (4.35,0) {$+$};

  \foreach \left/\center/\right in {0/1.05/1.85,2.5/3.25/4} {
    \draw[dressed] (\left,0.38) -- (\center-0.345,0.38);
    \draw[fermion] (\left,-0.38) -- (\center-0.345,-0.38);
    \draw[dressed] (\center+0.345,0.38) -- (\right,0.38);
    \draw[fermion] (\center+0.345,-0.38) -- (\right,-0.38);
  }
  \node[above] at (0.32,0.43) {$K$};
  \node[below] at (0.32,-0.68) {$Q-K$};
  \node[above] at (1.62,0.43) {$K'$};
  \node[below] at (1.62,-0.68) {$Q-K'$};

  \draw[dressed] (4.75,0.38) -- (5.105,0.38);
  \draw[fermion] (4.75,-0.38) -- (5.105,-0.38);
  \draw[dressed] (5.795,0.38) -- (6.305,0.38);
  \draw[fermion] (5.795,-0.38) -- (6.305,-0.38);
  \draw[dressed] (6.995,0.38) -- (7.35,0.38);
  \draw[fermion] (6.995,-0.38) -- (7.35,-0.38);
\end{tikzpicture}
  \caption{Particle-particle ladder for $\mathcal T_{pp}(K,K';Q)$.
  Light shading denotes the static effective pairing interaction
  $U_{\rm eff}$, including the particle-hole corrections, which serves as
  the irreducible vertex in the particle-particle channel. Dark shading
  denotes the full pair scattering matrix $\mathcal T_{pp}$ obtained by
  resumming the particle-particle ladders built from $U_{\rm eff}$.
  External four-momenta are labeled on the left-hand side.
  Thick and thin lines denote the dressed and bare propagators,
  respectively.}
  \label{fig:pair-momentum-routing}
\end{figure}
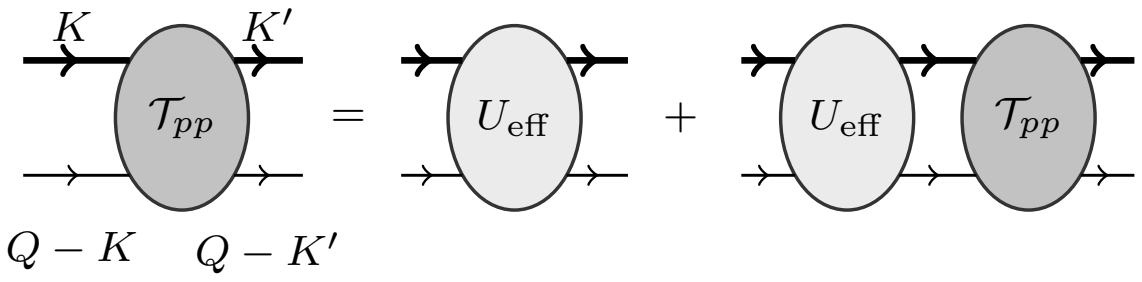

We extend this interaction to the $GG_0$ pairing-fluctuation framework by
evaluating the particle-hole bubble with one dressed and one bare
propagator \cite{Chen2016ParticleHole},
\begin{equation}
  \chi_{ph}(P)=\sum_K G(K)G_0(K-P).
\end{equation}
In this convention the static bubble is negative; its Lindhard-sign
counterpart is $\mathcal X_{ph}(\mathbf p)=-\chi_{ph}(\mathbf p,0)$.
For computational simplicity, we retain only the static momentum dependence
of the induced interaction.
Replacing $\chi_0$ by $\mathcal X_{ph}$ in
Eq.~\eqref{eq:bare-induced-interaction} and including the bare interaction
defines two static kernels,
\begin{equation}
  \begin{aligned}
    g_1(\mathbf p)&=\frac{U}{1-U\mathcal X_{ph}(\mathbf p)},\\
    g_2(\mathbf p)&=\frac{U^3\mathcal X_{ph}^2(\mathbf p)}
                             {1-U^2\mathcal X_{ph}^2(\mathbf p)}.
  \end{aligned}
  \label{eq:screened-kernels}
\end{equation}
The static effective interaction is
\begin{equation}
  \begin{aligned}
    U_{\rm eff}(\mathbf k,\mathbf k';\mathbf q)
      &=g_1(\mathbf k+\mathbf k'-\mathbf q)\\
      &\quad+g_2(\mathbf k-\mathbf k').
  \end{aligned}
  \label{eq:effective-relative-kernel}
\end{equation}
For a pair of total momentum $\mathbf q$, introduce the relative momenta
$\mathbf p=\mathbf k-\mathbf q/2$ and
$\mathbf p'=\mathbf k'-\mathbf q/2$, so that
$U_{\rm eff}(\mathbf p,\mathbf p')=
g_1(\mathbf p+\mathbf p')+g_2(\mathbf p-\mathbf p')$.
The momentum routing and the particle-particle ladder are illustrated in
Fig.~\ref{fig:pair-momentum-routing}. The two kernels therefore depend on
the sum and difference of the relative momenta, respectively.
The interaction is retained on the paramagnetic side of its
particle-hole poles.

The lattice symmetry permits a separable expansion in real, orthonormal
symmetry-adapted harmonics $\phi_a$,
\begin{equation}
  \begin{aligned}
    U_{\rm eff}(\mathbf p,\mathbf p')
      &=\boldsymbol\phi^{T}(\mathbf p)\,\mathbf g\,
          \boldsymbol\phi(\mathbf p')\\
      &=\sum_a g_a\phi_a(\mathbf p)\phi_a(\mathbf p').
  \end{aligned}
  \label{eq:separable-induced-vertex}
\end{equation}
Here $\boldsymbol\phi(\mathbf p)$ collects the retained harmonics and
$[\mathbf g]_{ab}=g_a\delta_{ab}$ is their diagonal interaction matrix.
The harmonics span the irreducible representations of $D_4$, including
higher harmonics within each representation. Along the interlayer direction
we keep only the constant basis function; the finite hopping $t_z$ is still
retained in the fermion dispersion.
The construction and Fourier-index convention of this basis are given
in Appendix~\ref{app:partial-waves}.

Inserting Eq.~\eqref{eq:separable-induced-vertex} into the particle-particle
ladder gives a matrix pair propagator,
\begin{equation}
  \begin{aligned}
    \mathbf t(Q)&=[\mathbf g^{-1}+\boldsymbol\chi(Q)]^{-1},\\
    \chi_{ab}(Q)&=\sum_K\phi_a(\mathbf k)\phi_b(\mathbf k)\\
      &\quad\times G(\mathbf k+\mathbf q/2,i\omega_n)
          G_0(\mathbf q/2-\mathbf k,i\Omega_m-i\omega_n).
  \end{aligned}
  \label{eq:matrix-pair-propagator}
\end{equation}
Both form factors are evaluated at the fixed relative momentum; only
the fermion momenta carry the shifts $\pm\mathbf q/2$. Thus the
finite-$Q$ scattering amplitude is
\begin{equation}
  \begin{aligned}
    \mathcal T_{pp}(K,K';Q)
      &=\boldsymbol\phi^{T}(\mathbf k-\mathbf q/2)\,
          \mathbf t(Q)\,
          \boldsymbol\phi(\mathbf k'-\mathbf q/2).
  \end{aligned}
  \label{eq:pair-scattering-amplitude}
\end{equation}
At $Q=0$, the $GG_0$ Matsubara sum reduces to
\begin{equation}
  \chi_{ab}(0)=\sum_{\mathbf k}\phi_a(\mathbf k)\phi_b(\mathbf k)
                   \frac{1-2f(E_{\mathbf k})}{2E_{\mathbf k}},
\end{equation}
where $E_{\mathbf k}=(\xi_{\mathbf k}^2+\Delta_{\mathbf k}^2)^{1/2}$.
Crystal symmetry makes this matrix block diagonal between inequivalent
pairing representations, but harmonics belonging to the same
representation generally remain coupled.
The Thouless criterion can therefore be evaluated within the relevant
representation block, reducing the matrix dimension without neglecting
the coupling among its harmonics.
To identify the pairing mode that becomes critical, we diagonalize each
block of $\mathbf t(0)$. Equation~\eqref{eq:pair-scattering-amplitude}
then takes the spectral form
\begin{equation}
  \mathcal T_{pp}(\mathbf k,\mathbf k';0)
    =\sum_{\alpha,r}\varphi_{\alpha r}(\mathbf k)\,
       \tau_{\alpha r}\,\varphi_{\alpha r}^{*}(\mathbf k'),
  \label{eq:pair-spectral-decomposition}
\end{equation}
where $\alpha$ labels a representation and $r$ its eigenmodes, with
$\varphi_{\alpha r}(\mathbf k)=\sum_{a\in\alpha}
\psi_{\alpha r,a}\phi_a(\mathbf k)$.
The eigenvalues $\tau_{\alpha r}$ quantify the scattering response of
these modes; a divergence identifies a vanishing eigenvalue of the
inverse pair propagator.

Let $\mathbf M(Q)=\mathbf g^{-1}+\boldsymbol\chi(Q)$. At the transition,
$\lambda_{\rm sc}(Q)$ denotes the eigenvalue branch that vanishes at
$Q=0$, with corresponding eigenvector $\boldsymbol\psi_{\rm sc}(Q)$:
\begin{equation}
  \mathbf M(Q)\boldsymbol\psi_{\rm sc}(Q)
    =\lambda_{\rm sc}(Q)\boldsymbol\psi_{\rm sc}(Q).
\end{equation}
The matrix Thouless criterion and the corresponding pairing form factor are
\begin{equation}
  \begin{gathered}
    \lambda_{\rm sc}(0)=0,\\
    \varphi_{\mathbf k}=\sum_a\psi_{{\rm sc},a}(0)\phi_a(\mathbf k).
  \end{gathered}
  \label{eq:matrix-thouless}
\end{equation}
Here $\varphi_{\mathbf k}$ is the normalized pairing form factor.
The normalized vector $\boldsymbol\psi_{\rm sc}(0)$ determines its symmetry
and relative harmonic weights.
For an isolated critical eigenvalue, the full pair-propagator matrix can
be separated into its critical contribution and the remaining modes:
\begin{equation}
  \mathbf t(Q)=
    \frac{\boldsymbol\psi_{\rm sc}(Q)
          \widetilde{\boldsymbol\psi}_{\rm sc}^{\dagger}(Q)}
         {\lambda_{\rm sc}(Q)}+\mathbf t_{\rm reg}(Q).
  \label{eq:matrix-soft-pole}
\end{equation}
The right and left eigenvectors obey
$\widetilde{\boldsymbol\psi}_{\rm sc}^{\dagger}\boldsymbol\psi_{\rm sc}=1$
and coincide at the Hermitian point $Q=0$. Their projector depends on
$Q$, while $\mathbf t_{\rm reg}$ is regular at the transition.

Near the superconducting transition, pairing fluctuations are enhanced
around $Q=0$, where $\lambda_{\rm sc}$ vanishes at $T_c$. We assume that this
critical contribution dominates the pairing self-energy and neglect
$\mathbf t_{\rm reg}$. Its concentration at low frequency and momentum
motivates the expansion
\begin{equation}
  \lambda_{\rm sc}(Q)\simeq
    a_0(i\Omega_m-\Omega_{\mathbf q}),
  \label{eq:critical-eigenvalue-expansion}
\end{equation}
where $\Omega_{\mathbf q}$ is the pair dispersion introduced in Sec.~II A.
The constant term fixes $\mu_{\rm pair}=\lambda_{\rm sc}(0)/a_0$.
The numerator in Eq.~\eqref{eq:matrix-soft-pole} varies smoothly near
$Q=0$, whereas
the singular dependence resides in $1/\lambda_{\rm sc}(Q)$.
Keeping the leading residue therefore gives
\begin{equation}
  \mathbf t(Q)\simeq
    \frac{\boldsymbol\psi_0\boldsymbol\psi_0^{\dagger}}
         {a_0(i\Omega_m-\Omega_{\mathbf q})},
  \qquad \boldsymbol\psi_0=\boldsymbol\psi_{\rm sc}(0).
  \label{eq:critical-matrix-approximation}
\end{equation}

Over the same small-$Q$ region, the external form factors and
$G_0(Q-K)$ can be replaced by their $Q=0$ values. The self-energy then
reduces to the pseudogap form of Sec.~II A,
\begin{equation}
  \begin{aligned}
    \Sigma_{\rm pg}(K)&\simeq
      -\Delta_{\rm pg}^{2}|\varphi_{\mathbf k}|^2G_0(-K),\\
    \Delta_{\mathbf k}&=\Delta_{\rm pg}\varphi_{\mathbf k},
  \end{aligned}
\end{equation}
with the linear-frequency thermal closure
\begin{equation}
  \Delta_{\rm pg}^{2}\simeq\frac{1}{a_0}
    \int_{[-\pi,\pi]^3}\frac{d^3q}{(2\pi)^3}\,
       n_B(\Omega_{\mathbf q}).
  \label{eq:linear-matrix-gap-closure}
\end{equation}
The second-order frequency correction retained in the numerical
evaluation is given in Appendix~\ref{app:frequency-expansion}.
The gap thus inherits the momentum dependence of the critical pair mode,
including its higher harmonics. Through $G$, this gap feeds back into
$\chi_{ph}$, $\mathbf g$, and $\boldsymbol\chi$
\cite{Chen2016ParticleHole}. At fixed $U$ and $n$, the Thouless
criterion, number equation, pseudogap closure, and eigenvector condition
jointly determine $T_c$, $\mu$, $\Delta_{\rm pg}$, and the gap shape.

At the transition, the expansion coefficients follow from eigenvalue derivatives at fixed
$T$, $\mu$, gap, and static induced interaction. The momentum curvature
includes eigenvector variation through the reduced inverse
\begin{equation}
  \mathbf R=\sum_{r\ne{\rm sc}}
    \frac{\boldsymbol\psi_r(0)\boldsymbol\psi_r^{\dagger}(0)}
         {\lambda_r(0)}.
\end{equation}
Evaluating derivatives at $Q=0$, for $i=x,z$, gives
\begin{equation}
  \begin{aligned}
    a_0&=\boldsymbol\psi_0^{\dagger}
            \frac{\partial\boldsymbol\chi}{\partial(i\Omega_m)}
            \boldsymbol\psi_0,\\
    \xi_i^2&=\boldsymbol\psi_0^{\dagger}\left[
       -\frac12\frac{\partial^2\boldsymbol\chi}{\partial q_i^2}
       +\frac{\partial\boldsymbol\chi}{\partial q_i}\,
        \mathbf R\,\frac{\partial\boldsymbol\chi}{\partial q_i}
       \right]\boldsymbol\psi_0.
  \end{aligned}
  \label{eq:soft-mode-derivatives}
\end{equation}
Matching the small-momentum curvature in the linear-frequency limit gives
$b_{xy}=\xi_{xy}^{2}/a_0$ and $b_z=\xi_z^{2}/a_0$.
The frequency derivative is defined through the analytic continuation of
the susceptibility in $i\Omega_m$.
Although $\mathbf M(0)$ is block diagonal in irreducible representations,
its momentum derivatives can connect different representations. At finite
$\mathbf q$, the eigenvector need not remain within its $Q=0$ symmetry
block. These contributions enter the eigenvalue curvature even though
the pole residue in Eq.~\eqref{eq:critical-matrix-approximation} is
evaluated at $Q=0$.

\suppressfloats[t]
\section{Numerical Results and Discussion}

\subsection{Effective interaction and pairing symmetry}

We first examine how the momentum structure of the induced interaction
selects a pairing channel. Its two contributions in
Eq.~\eqref{eq:effective-relative-kernel} depend on the sum and difference
of the relative momenta, with their momentum dependence inherited from
the dressed particle-hole response. To display this structure, we consider
the static kernel $g_1(\mathbf p)$.

\begin{figure}[!t]
  \centering
  \includegraphics[width=\columnwidth]{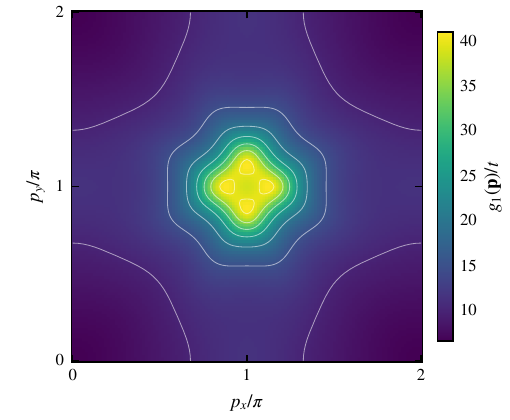}
  \caption{Static effective interaction kernel $g_1(\mathbf p)$ in the $p_z=0$
  plane for $n=0.85$, $U=4t$, $T_c/t\simeq0.193$, and
  $\Delta_{\rm pg}/t\simeq1.070$.}
  \label{fig:gamma1-momentum}
\end{figure}

Figure~\ref{fig:gamma1-momentum} shows this kernel for $n=0.85$ and
$U=4t$, with $T_c/t\simeq0.193$ and $\Delta_{\rm pg}/t\simeq1.070$.
The transition temperature, chemical potential, pseudogap amplitude, and
$B_1$ gap form factor are obtained by jointly solving the Thouless,
number, and pseudogap equations together with the gap eigenvector
condition of Sec.~II C. The resulting propagators enter the static
$GG_0$ particle-hole response, from which $g_1$ follows through
Eq.~\eqref{eq:screened-kernels}.

The enhancement is concentrated around the
antiferromagnetic wave vector, with shallow symmetry-related maxima
slightly displaced from $(\pi,\pi)$ at this density. The interaction is
much weaker at small momentum transfer. This pronounced momentum
selectivity, rather than a uniformly attractive interaction, is the
relevant ingredient for sign-changing pairing.

The local Hubbard repulsion disfavors an on-site pair amplitude, whereas
the induced interaction enhances scattering near
$\mathbf Q_{\rm AF}=(\pi,\pi)$.
For a repulsive pairing kernel, such scattering favors a gap that changes
sign between the connected momenta.

\begin{table}[!t]
  \caption{Partial-wave interaction coefficients at the representative
  state. Representations listed together share the same coupling
  for the specified Fourier indices $(m,n)$.
  The $(0,0)$ entry corresponds to the constant $A_1$ basis function.}
  \label{tab:gg0-orbit-couplings}
  \begin{ruledtabular}
  \begin{tabular}{ccc}
  Fourier indices & Representation & $g_a/t$\\
  $(0,0)$ & $A_1$ & $16.043$\\
  $(1,0)$ & $A_1,B_1$ & $-3.631$\\
          & $E$ & $1.263$\\
  $(1,1)$ & $A_1,B_2$ & $1.682$\\
          & $E$ & $-0.558$\\
  $(2,0)$ & $A_1,B_1$ & $1.339$\\
          & $E$ & $-0.449$\\
  $(2,1)$ & $A_1,A_2,B_1,B_2$ & $-1.003$\\
          & $E$ & $0.339$
  \end{tabular}
  \end{ruledtabular}
\end{table}

\begin{figure}[t]
  \centering
  \includegraphics[width=\columnwidth]{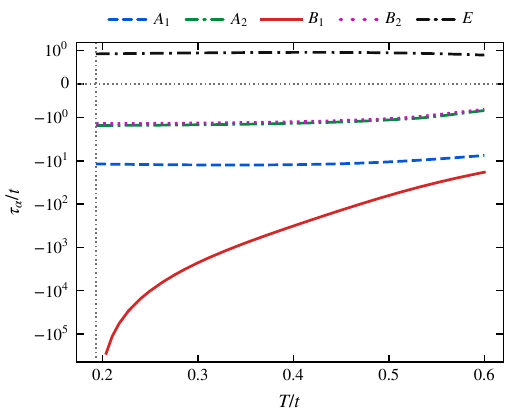}
  \caption{Temperature dependence of the pair propagator at
  $U=4t$ and $n=0.85$.
  Each curve shows the eigenvalue $\tau_{\alpha}/t$ of $\mathbf t(0;T)$
  for the dominant pairing channel in the corresponding irreducible
  representation, on a symmetric logarithmic scale, linear within
  $|\tau_{\alpha}/t|<1$.
  The normal-state solutions have a finite pair chemical potential
  above the transition.
  The dotted vertical line marks $T_c$, where the $B_1$ eigenvalue
  diverges and no finite value is plotted.}
  \label{fig:gg0-temperature-spectra}
\end{figure}

Table~\ref{tab:gg0-orbit-couplings} lists representative couplings from
the 121-harmonic partial-wave expansion in
Eq.~\eqref{eq:separable-induced-vertex}, where $g_a$ is the coupling
of the corresponding harmonic.
The strongest attraction, $g_a/t\simeq-3.631$, is shared by the $(1,0)$
extended-$s$ and $d_{x^2-y^2}$ harmonics.
The pairing response is governed jointly by the interaction coefficients
and the pair susceptibility. Their combined effect is resolved by
comparing the eigenvalues $\tau_{\alpha r}$ in
Eq.~\eqref{eq:pair-spectral-decomposition}.
Figure~\ref{fig:gg0-temperature-spectra} shows the temperature dependence
of the pair-propagator spectra at $U=4t$ and $n=0.85$, with the chemical
potential, pseudogap amplitude, and gap form factor determined
self-consistently at each temperature. For each representation $\alpha$,
$\tau_{\alpha}$ denotes the eigenvalue associated with its leading pairing mode.
The $B_1$ eigenvalue grows in magnitude on approaching the transition,
where the pair propagator develops a pole.
The eigenvalues in the other representations remain finite and vary
comparatively weakly. Thus, although the lowest extended-$s$ and
$d_{x^2-y^2}$ harmonics have equal interaction coefficients, their
coupling to the fermionic susceptibility selects the $B_1$ pairing
instability along this normal-state branch.

The harmonic $\cos k_x-\cos k_y$ satisfies the sign reversal associated
with scattering near $\mathbf Q_{\rm AF}$ and has no on-site component.
This structure provides a physical interpretation of the identified
$d_{x^2-y^2}$ instability in terms of spin-fluctuation-mediated pairing
\cite{Scalapino1986SDW,Scalapino2012CommonThread}, while allowing higher
harmonics within the same representation to contribute to the gap.

The interaction and pairing wave function are coupled through the
fermionic spectrum. The excitation gap modifies the dressed propagator
entering $\chi_{ph}$ and hence the strength and momentum profile of both
induced kernels. This feedback distinguishes the present calculation
from one with a fixed normal-state pairing interaction. The transition
temperature additionally depends on the spectral weight and dispersion
of noncondensed pairs, as discussed next.

\subsection{Transition temperature and pseudogap}

\begin{figure}[t]
  \centering
  \includegraphics[width=\columnwidth]{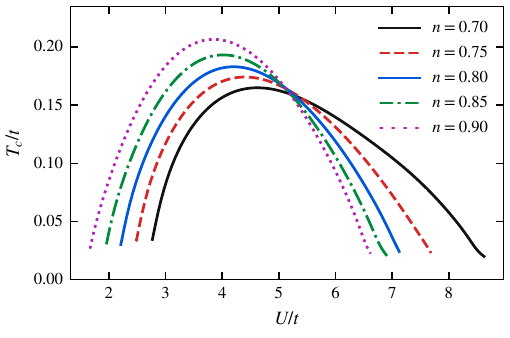}
  \caption{Transition temperature with a momentum-dependent gap.
  The curves show the dependence on on-site repulsion for different particle densities.}
  \label{fig:selfconsistent-tc}
\end{figure}

Figure~\ref{fig:selfconsistent-tc} presents the transition temperature as a
function of the on-site repulsion for particle densities near half filling.
The momentum dependence of $\Delta_{\mathbf k}$ within the $B_1$
representation is determined self-consistently together with its
amplitude and the chemical potential, with $t_z/t=0.01$.
For these curves, the pseudogap evaluation also retains the
quadratic frequency term of the inverse pair propagator
(Appendix~\ref{app:frequency-expansion}).
The thermal closure uses the periodic lattice
momentum dispersion of Sec.~II C, integrated over the cubic Brillouin zone.
The harmonic cutoff and the accuracy of the interaction reconstruction
are discussed in Appendix~\ref{app:accuracy}.

The transition-temperature curves exhibit a dome-like dependence on $U$,
reflecting the interplay between spin-fluctuation-mediated pairing and
pairing fluctuations. Increasing $U$ from weak coupling enhances the
antiferromagnetic spin response and makes the induced interaction more
strongly momentum dependent. In particular, the enhanced scattering near
$\mathbf Q_{\rm AF}$ strengthens the attractive projection onto the
$d$-wave pairing channel, giving rise to the initial increase of $T_c$
\cite{Scalapino1986SDW,Scalapino2012CommonThread}.

At stronger repulsion, the feedback of noncondensed pairs on the fermionic
spectrum suppresses $T_c$, producing the descending side of the dome.
The increasing importance of pairing fluctuations separates pair formation
from superconducting phase coherence, so enhanced pairing correlations
no longer imply a higher condensation temperature.

The density dependence of the superconducting domes reflects the
evolution of antiferromagnetic correlations near half filling.
Antiferromagnetic correlations provide
the pairing interaction, but the associated ordered phase is a competing
state that can limit the superconducting region. As $n$ approaches half
filling, stronger antiferromagnetic correlations enhance the
momentum-dependent pairing interaction already at smaller $U$.
Correspondingly, the superconducting domes shift toward weaker
repulsion. The antiferromagnetic instability is likewise expected to
move toward smaller $U$, constraining the high-$U$ side of the
superconducting region. This accounts qualitatively for the leftward
shift of the curves and the more rapid decrease of $T_c$ on their
high-$U$ sides near half filling. The present curves describe the
superconducting instability of the paramagnetic state. The phase boundary
of the antiferromagnetically ordered state has not yet been calculated.

\begin{figure}[t]
  \centering
  \includegraphics[width=\columnwidth]{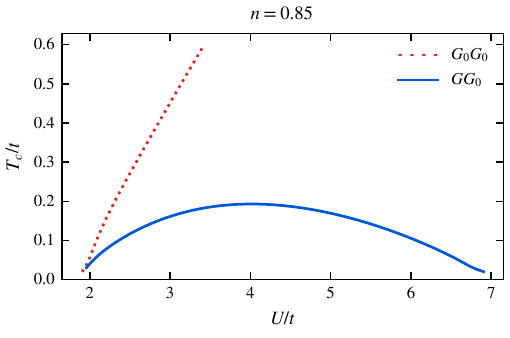}
  \caption{Bare-propagator reference (dotted) and
  $GG_0$ pairing-fluctuation result (solid) at $n=0.85$. The $G_0G_0$ reference
  solves the Thouless and bare particle-number equations with
  $\Delta=0$, whereas the pairing-fluctuation calculation includes the pseudogap
  equation and determines the gap shape. Parameters are as in
  Fig.~\ref{fig:selfconsistent-tc}, with the same retained interaction harmonics.}
  \label{fig:bare-vs-dressed-tc}
\end{figure}

To assess the role of pairing fluctuations, Fig.~\ref{fig:bare-vs-dressed-tc}
compares the pairing-fluctuation result with a bare-propagator reference at
$n=0.85$. In the reference calculation, both susceptibilities are
evaluated with $G_0G_0$, and the excitation gap is set to zero. The
temperature is determined solely by the Thouless criterion and the bare
particle-number equation; no pseudogap equation is imposed. The lattice
dispersion, momentum grid, and harmonic space are unchanged. The bare
curve therefore represents a normal-state pairing instability rather
than a fluctuation-corrected condensation temperature.
Within this approximation, we identify this pairing-onset scale with an
estimate of the pseudogap onset temperature $T^*$.

Over the computed interval, the bare instability temperature increases
monotonically with $U$, whereas the pairing-fluctuation result reaches a maximum and
subsequently decreases. The contrast demonstrates that the strengthening
of the induced pairing interaction does not by itself explain the
superconducting dome. With increasing $U$, noncondensed pairing
correlations distinguish the condensation temperature from the bare
pairing scale. This comparison incorporates
both the pseudogap constraint on condensation and the gap-induced
modification of the particle-hole interaction. Together, these effects distinguish the
superconducting transition from the bare normal-state pairing instability.

\begin{figure}[!htbp]
  \centering
  \includegraphics[width=\columnwidth]{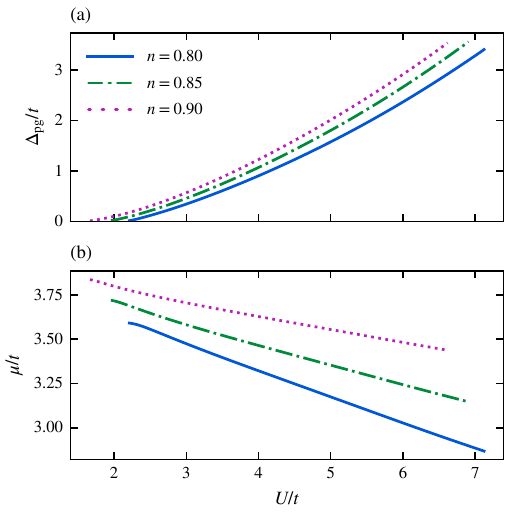}
  \caption{(a) Pseudogap amplitude and (b) chemical potential along the
  transition-temperature curves for $n=0.80$, $0.85$,
  and $0.90$. All parameters and conventions are the same as in
  Fig.~\ref{fig:selfconsistent-tc}. Each point is evaluated at its
  corresponding $T_c(U,n)$.}
  \label{fig:selfconsistent-gap-mu}
\end{figure}

\begin{figure*}[!t]
  \centering
  \includegraphics[width=\textwidth]{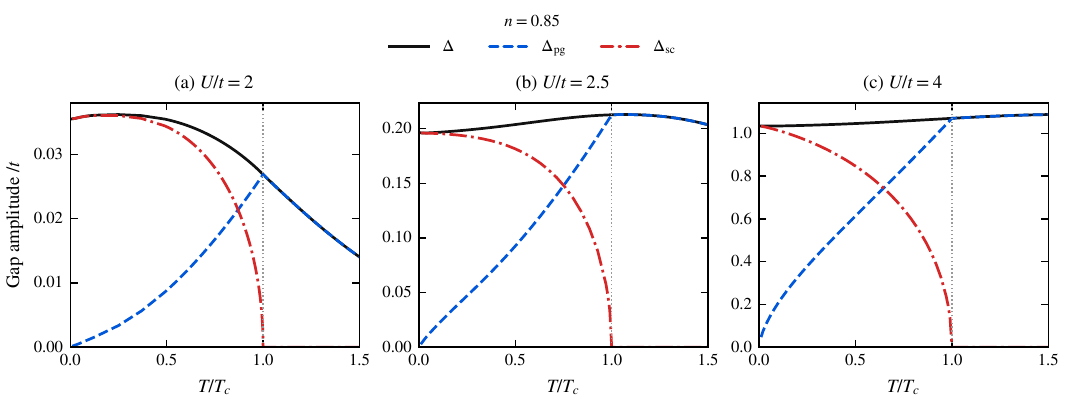}
  \caption{Temperature dependence of the total excitation-gap amplitude
  $\Delta$ (black solid), pseudogap amplitude $\Delta_{\rm pg}$ (blue dashed),
  and superconducting amplitude $\Delta_{\rm sc}$ (red dash-dotted) at
  $n=0.85$, for (a) $U/t=2$, (b) $2.5$, and (c) $4$.
  Temperature is normalized by the corresponding transition temperature,
  $T_c/t=0.042$, $0.117$, and $0.193$, respectively.
  Vertical dotted lines mark $T=T_c$.}
  \label{fig:temperature-gap-evolution}
\end{figure*}

Figure~\ref{fig:selfconsistent-gap-mu} shows the evolution of the pseudogap
amplitude and chemical potential along the transition line. Increasing $U$
enhances pairing correlations, with a larger fraction of fermions
participating in noncondensed pairs and fewer remaining as unpaired
low-energy excitations. Within the pairing-fluctuation description, this
redistribution is reflected in the growth of the pseudogap [panel (a)]
and the decrease of the chemical potential at fixed total density
[panel (b)]. The two trends thus characterize the increasing importance
of pairing in the fermionic spectrum. In particular, the pseudogap
continues to grow on the descending side of the superconducting dome:
the suppression of $T_c$ does not imply a reduction of pairing
correlations, since the formation of noncondensed pairs does not by
itself establish superconducting phase coherence.

The temperature dependence of these pairing contributions is shown in
Fig.~\ref{fig:temperature-gap-evolution}. The gap entering the fermionic
spectrum satisfies $\Delta^2=\Delta_{\rm sc}^2+\Delta_{\rm pg}^2$, with a
common momentum-dependent form factor determined at each temperature.
Below $T_c$, the pair chemical potential vanishes and the Thouless
condition remains satisfied. Above $T_c$, $\Delta_{\rm sc}=0$, while a
finite pair chemical potential enters the pseudogap equation.
On warming through the superconducting state, the condensate contribution
decreases and vanishes at $T_c$, whereas the thermal population of
noncondensed pairs increases.

At $U/t=2$, the pseudogap is appreciably smaller than the low-temperature
excitation gap and decreases substantially above $T_c$. When the pseudogap
is larger, the total excitation gap depends only weakly on temperature,
as illustrated by $U/t=4$. Notably, the total gap even increases with
temperature over part of the displayed interval, rather than exhibiting
the usual thermal suppression expected for a fixed pairing interaction.
A possible origin is the temperature dependence of the induced
interaction itself: the particle-hole susceptibility changes with both
temperature and the pairing-modified fermionic spectrum, thereby
modifying the attractive projections of the effective interaction.
This feedback may compete with thermal suppression and contribute to the
positive temperature dependence of the total gap.

\subsection{Momentum dependence of the gap}

\begin{figure*}[!t]
  \centering
  \includegraphics[width=\textwidth]{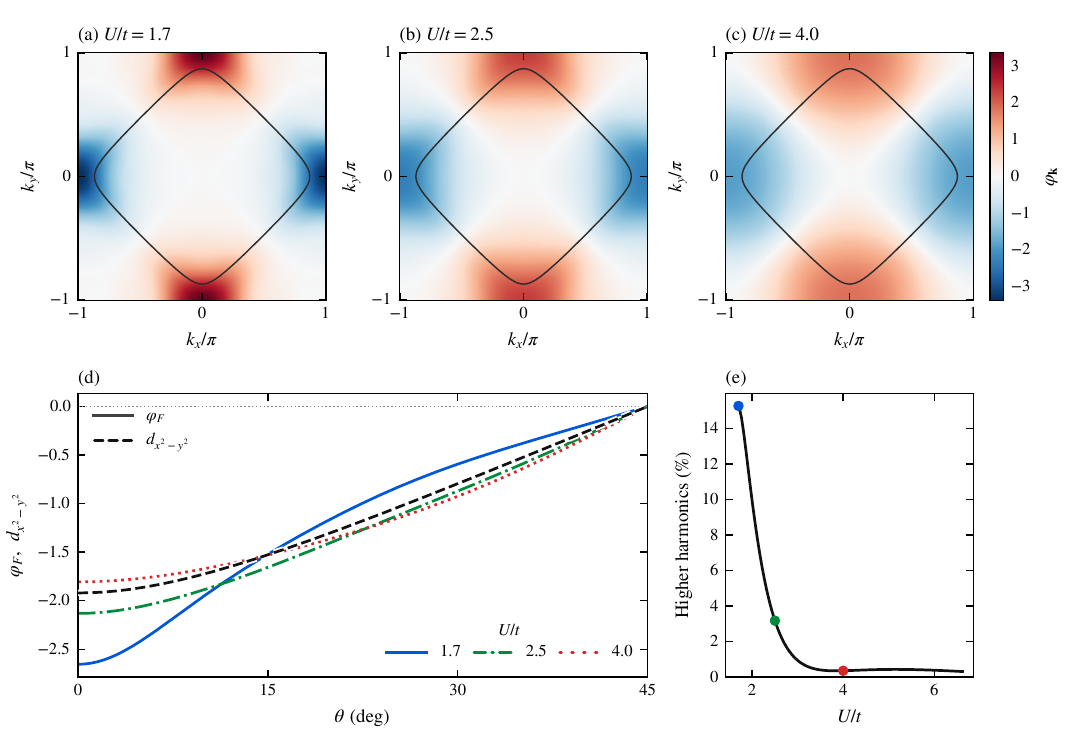}
  \caption{Gap structure at $n=0.90$ along $T_c(U)$.
  (a)--(c) Form factor $\varphi_{\mathbf k}$ at $U/t=1.7$, $2.5$, and
  $4.0$, respectively, in the $k_z=0$ plane, with the common color scale
  shown at the right.
  Black contours show the zero-temperature normal-state Fermi surface
  of the noninteracting band at $n=0.90$.
  (d) Angular profiles of $\varphi_F$ and
  $d_{x^2-y^2}(\mathbf k)=\cos k_x-\cos k_y$ along the
  common normal-state Fermi surface for the same three interactions.
  Colors denote $U/t$; colored curves denote $\varphi_F$, and the black
  dashed line denotes $d_{x^2-y^2}$.
  The polar angle $\theta$ runs from the
  antinode to the diagonal node.
  (e) Total weight of all $B_1$ harmonics other than the lowest one,
  expressed as a percentage of the Brillouin-zone norm. Colored markers
  identify the three representative states.}
  \label{fig:selfconsistent-gap-shape}
\end{figure*}

Within the $B_1$ representation, the gap profile evolves with interaction
strength. Figures~\ref{fig:selfconsistent-gap-shape}(a)--(c)
illustrate this evolution along the $n=0.90$ transition curve at
$U/t=1.7$, $2.5$, and $4.0$. The diagonal nodes and the sign reversal
across $k_x=k_y$ persist, while higher harmonics modify the near-nodal profile.

\begin{figure*}[!t]
  \centering
  \includegraphics[width=\textwidth]{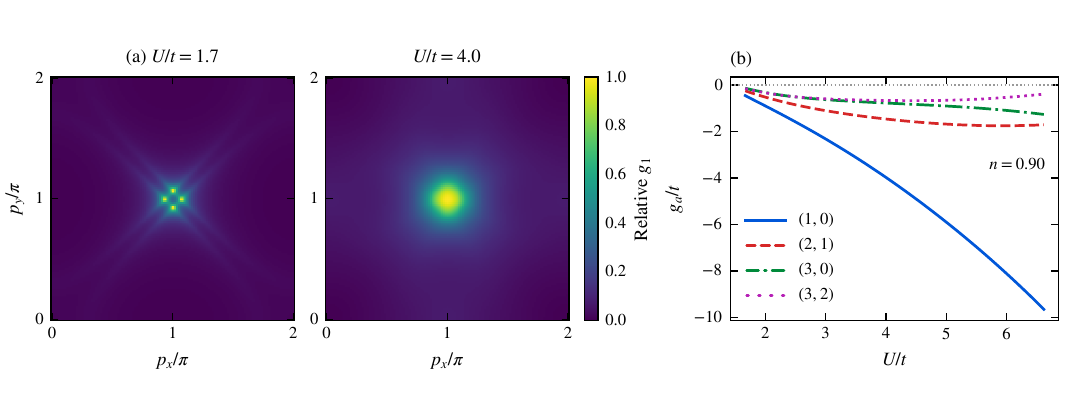}
  \caption{Momentum structure and harmonic projections of the pairing
  interaction along the $n=0.90$ transition curve. (a) Momentum maps
  of $g_1$ in the $p_z=0$ plane at $U/t=1.7$ and $4.0$. Colors show
  $(g_1-g_{1,\min})/(g_{1,\max}-g_{1,\min})$, evaluated separately for
  each state. (b) Full interaction coefficients $g_a$ in
  Eq.~\eqref{eq:separable-induced-vertex} for four $B_1$ harmonics,
  including the contributions from both $g_1$ and $g_2$. Fourier indices
  follow Table~\ref{tab:gg0-orbit-couplings}; negative coefficients denote
  attraction. The coefficients are evaluated in the orthonormal
  partial-wave basis and are distinct from the gap weights in
  Table~\ref{tab:gap-harmonic-weights}.}
  \label{fig:tph1-b1-harmonics}
\end{figure*}

Figures~\ref{fig:selfconsistent-gap-shape}(d) and (e) relate the angular
gap profiles to their harmonic content. Harmonic weights are the squared
amplitudes of the normalized expansion coefficients; panel (e) shows
the combined weight of the 14 harmonics beyond the lowest one.
Panel (d) compares $\varphi_F$ and the lowest harmonic
$d_{x^2-y^2}(\mathbf k)=\cos k_x-\cos k_y$ along a common normal-state
Fermi surface at $k_z=0$.
The reference chemical potential follows from the zero-temperature
number equation for the ungapped band at $n=0.90$, and the polar angle
runs from the antinode at $\theta=0$ to the diagonal node at
$\theta=45^\circ$. At $U/t=1.7$, $|\varphi_F|$ is enhanced near the
antinodal end and reduced over an intermediate angular range relative
to the lowest harmonic. This departure accompanies a higher-harmonic
weight of about $15\%$ in panel (e). Table~\ref{tab:gap-harmonic-weights}
shows that the largest correction comes from the $(2,1)$ harmonic,
proportional to $\cos2k_x\cos k_y-\cos k_x\cos2k_y$.
The $U/t=2.5$ state has an intermediate profile, whereas at $U/t=4.0$
the lowest-harmonic weight reaches $99.64\%$ and the angular dependence
more closely follows $d_{x^2-y^2}$, with small deviations remaining.
The momentum-space maps show the associated redistribution of gap
amplitude within each symmetry-related lobe. The diagonal nodes remain,
and no additional nodes appear along the displayed contours. Over these
representative states, the profiles approach the lowest harmonic as $U$
increases, although the higher-harmonic weight is not strictly monotonic
over the full interaction range.

\begin{table}[!t]
  \caption{Weights of the principal $B_1$ gap harmonics at $n=0.90$,
  in percent. The columns give two representative states along the
  transition line in Fig.~\ref{fig:selfconsistent-gap-shape}.
  Fourier indices follow the convention of
  Table~\ref{tab:gg0-orbit-couplings}. Individual harmonics are ordered
  by decreasing weight in the lower-$U$ state.}
  \label{tab:gap-harmonic-weights}
  \begin{ruledtabular}
  \begin{tabular}{lrr}
  Fourier indices & $U/t=1.7$ & $4.0$\\
  $(1,0)$ & $84.728$ & $99.637$\\
  $(2,1)$ & $13.033$ & $0.094$\\
  $(3,2)$ & $1.421$ & $0.025$\\
  $(3,0)$ & $0.126$ & $0.161$\\
  $(2,0)$ & $0.107$ & $0.075$\\
  Other $B_1$ harmonics & $0.585$ & $0.007$
  \end{tabular}
  \end{ruledtabular}
\end{table}

The interaction in Fig.~\ref{fig:tph1-b1-harmonics} helps explain this
evolution of the gap.
Figure~\ref{fig:tph1-b1-harmonics}(a) compares this interaction
at $U/t=1.7$ and $4.0$ along the transition line.
At small $U$ and low $T_c$, $g_1$ in
Eq.~\eqref{eq:screened-kernels} has a sharp peak near $(\pi,\pi)$;
at $U/t=4.0$, the peak is broader.
Figure~\ref{fig:tph1-b1-harmonics}(b)
shows the full interaction coefficients $g_a$ for four $B_1$
harmonics along the same transition line.
All four coefficients are attractive, but the magnitude of the $(1,0)$
coefficient increases more rapidly with $U$. The sharp low-$U$ peak
therefore accompanies a larger relative attraction in higher harmonics,
consistent with the greater departure of the gap from
$\cos k_x-\cos k_y$. As the peak broadens, the lowest-harmonic
attraction becomes more dominant, in line with its increased gap weight.
The gap coefficients are not, however, proportional to the interaction
coefficients: they follow from the critical eigenvector in
Eq.~\eqref{eq:matrix-thouless}, with the full interaction and the
off-diagonal susceptibility coupling harmonics within $B_1$.
Thus the harmonic content reflects both the induced attraction and its
weighting by the fermionic spectrum.

\begin{figure*}[!t]
  \centering
  \includegraphics[width=0.94\textwidth]{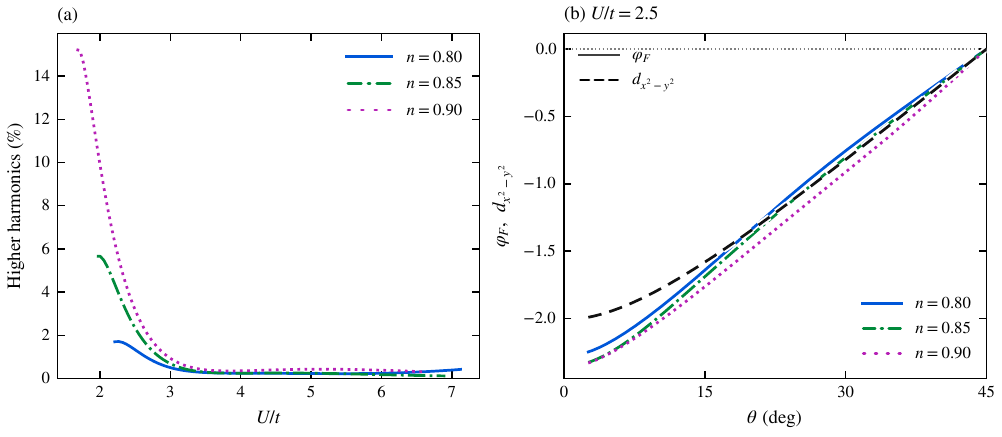}
  \caption{Density dependence of the gap structure.
  (a) Total higher-harmonic weight along the transition curves for
  $n=0.80$, $0.85$, and $0.90$.
  (b) Angular profiles at $U/t=2.5$, using the angular coordinate of
  Fig.~\ref{fig:selfconsistent-gap-shape}(d) along a common normal-state
  Fermi contour at half filling ($n=1$, $k_z=0$) for all three densities.}
  \label{fig:gap-density-comparison}
\end{figure*}

Figure~\ref{fig:gap-density-comparison} relates the density dependence
of the higher-harmonic weight to the angular gap profile. On the
low-$U$ side, panel (a) shows a larger higher-harmonic contribution
as the density approaches half filling. Panel (b) compares the
corresponding gap profiles at
$U/t=2.5$. All three profiles have a larger antinodal magnitude than the
lowest-harmonic reference, while their near-nodal behavior differs.
At $n=0.80$ and $0.85$, the gap magnitude is smaller than the reference
near the diagonal node, whereas at $n=0.90$ it is larger and approaches
zero more steeply. The density dependence therefore changes the angular
shape, not simply its overall amplitude, while preserving the diagonal
node. Such density-dependent
higher-harmonic structure is also found in spin-fluctuation pairing calculations
\cite{Parker2007HigherHarmonics,Parker2008HigherHarmonics}.

ARPES measurements on Bi2212 show that the gap approaches the lowest
$d$-wave harmonic with increasing hole doping, whereas underdoping
enhances deviations from this form, including a flatter near-nodal
profile \cite{Mesot1999GapAnisotropy}. This trend provides a qualitative
parallel to the enhanced higher-harmonic contributions near half filling
on the low-$U$ side of our transition curves. The measured
low-temperature spectral gaps serve here as a qualitative reference for
the momentum dependence of the pairing-induced gap.

\section{Conclusion}

\begingroup
\setlength{\parskip}{0pt}

We have studied spin-fluctuation-mediated pairing and pseudogap feedback
in the quasi-two-dimensional repulsive Hubbard model. A symmetry-adapted
partial-wave expansion combines the static induced interaction with
pairing-fluctuation equations that determine the gap amplitude and shape,
chemical potential, and transition temperature self-consistently.

The symmetry-resolved pair propagator identifies a leading $B_1$
instability at the representative state examined. Near half filling,
the transition-temperature curves form
domes that shift toward weaker repulsion as half filling is approached.
The pseudogap continues to grow on their descending sides, showing that
the reduction of $T_c$ does not imply a loss of pairing correlations.
Comparison with the bare-propagator reference demonstrates the importance
of noncondensed pairs, including both their constraint on condensation
and their feedback on the induced interaction.

The momentum-dependent gap retains $B_1$ symmetry and diagonal nodes,
while harmonic mixing changes its profile. At $n=0.90$, appreciable
departures from $\cos k_x-\cos k_y$ occur at low $U$ and diminish over
the representative larger-$U$ states. The leading corrections include
mixed Fourier harmonics. These low-$U$ deviations are enhanced near half
filling, whereas their evolution over the full interaction range also
depends on the momentum structure of the effective interaction.
Pairing symmetry thus does not uniquely specify the gap shape.

The quantitative results are subject to limitations of the present
approximation. The effective pairing interaction is treated as static,
and the fermionic self-energy includes pairing fluctuations but not the
additional contribution from spin fluctuations. Although the pairing
self-energy feeds back into the particle-hole response, the suppression
of this response by spin-fluctuation self-energy effects is not included.
The random-phase-approximation enhancement of the induced interaction
may therefore be overestimated. Consequently, the calculated $T_c$ may
be too high, and the superconducting domes may occur at weaker on-site
repulsion than in a more complete treatment. Assessing these possible
biases requires a dynamical interaction with self-consistent feedback
from both spin and pairing fluctuations.

The results also concern the paramagnetic state and do not locate the
boundary of antiferromagnetic order. Evaluating the pairing self-energy
with the full momentum and frequency convolution, including the
noncritical part of the pair propagator, would provide a direct test of
the critical-pole pseudogap approximation. These extensions would clarify
the quantitative extent of the superconducting region and the interplay
between magnetic and pairing correlations near half filling.
\par
\endgroup

\appendix
\section{Symmetry-adapted lattice harmonics}
\label{app:partial-waves}

The integer indices $(m,n)$ specify the Fourier components from which
the lattice harmonics are constructed. Starting from
$e^{i(mp_x+np_y)}$, rotations and reflections generate the displacements
$(\pm m,\pm n)$ and $(\pm n,\pm m)$. Their real linear combinations
belong to the irreducible representations of $D_4$. We choose
$m\geq n\geq0$ to avoid counting symmetry-related displacements more
than once. Here $\mathbf p$ is the relative momentum defined in
Sec.~II C, and the lattice spacing is unity. The indices $(m,n)$
specify the real-space lattice displacement associated with each
Fourier component.

For compactness, define $C_m^x=\cos(mp_x)$ and $S_m^x=\sin(mp_x)$,
with analogous definitions for $y$. For $m>n>0$, the four
one-dimensional representations have the normalized basis functions
\begin{equation}
  \begin{aligned}
    \phi_{A_1}^{(m,n)}
      &=\sqrt{2}\,(C_m^xC_n^y+C_n^xC_m^y),\\
    \phi_{A_2}^{(m,n)}
      &=\sqrt{2}\,(S_n^xS_m^y-S_m^xS_n^y),\\
    \phi_{B_1}^{(m,n)}
      &=\sqrt{2}\,(C_m^xC_n^y-C_n^xC_m^y),\\
    \phi_{B_2}^{(m,n)}
      &=-\sqrt{2}\,(S_m^xS_n^y+S_n^xS_m^y).
  \end{aligned}
  \label{eq:app-one-dimensional-harmonics}
\end{equation}
The two-dimensional representation $E$ is odd under
$\mathbf p\rightarrow-\mathbf p$. For $m>n>0$, there are two
independent $E$ doublets. Defining
$\theta_\pm=mp_x\pm np_y$ and $\vartheta_\pm=np_x\pm mp_y$,
one choice consistent with the harmonics used here is
\begin{equation}
  \begin{aligned}
    \boldsymbol\phi_{E,1}^{(m,n)}
      &=\begin{pmatrix}
          \sin\theta_+ +\sin\vartheta_+\\
          -\sin\theta_- -\sin\vartheta_-
        \end{pmatrix},\\
    \boldsymbol\phi_{E,2}^{(m,n)}
      &=\begin{pmatrix}
          -\sin\theta_- +\sin\vartheta_-\\
          \sin\theta_+ -\sin\vartheta_+
        \end{pmatrix}.
  \end{aligned}
  \label{eq:app-e-harmonics}
\end{equation}
Each component is a separate real basis function.

For the special indices $(m,0)$ and $(m,m)$, some of the general
combinations vanish or become dependent. The independent normalized
functions for $m>0$ are
\begin{equation}
  \begin{aligned}
    \phi_{A_1}^{(m,0)}&=C_m^x+C_m^y,&
    \phi_{B_1}^{(m,0)}&=C_m^x-C_m^y,\\
    \phi_{A_1}^{(m,m)}&=2C_m^xC_m^y,&
    \phi_{B_2}^{(m,m)}&=-2S_m^xS_m^y.
  \end{aligned}
  \label{eq:app-special-even-harmonics}
\end{equation}
Each set also contains one $E$ doublet,
\begin{equation}
  \begin{aligned}
    \boldsymbol\phi_E^{(m,0)}
      &=\begin{pmatrix}S_m^x+S_m^y\\S_m^y-S_m^x\end{pmatrix},\\
    \boldsymbol\phi_E^{(m,m)}
      &=\sqrt{2}\begin{pmatrix}
          \sin[m(p_x+p_y)]\\-\sin[m(p_x-p_y)]
        \end{pmatrix}.
  \end{aligned}
  \label{eq:app-special-e-harmonics}
\end{equation}
The index $(0,0)$ gives only the constant $A_1$ function,
$\phi_{A_1}^{(0,0)}=1$. There are no $A_2$ functions on the axes or
diagonals, no $B_2$ functions for $(m,0)$, and no $B_1$ functions
for $(m,m)$.

An overall sign of any basis function is conventional. In this
notation, $A_1$ contains the constant and extended-$s$ harmonics,
$B_1$ contains the $d_{x^2-y^2}$ harmonics, and $B_2$ contains the
$d_{xy}$ harmonics; $A_2$ is invariant under a quarter turn and odd
under both axial and diagonal reflections.

All the functions above have unit Brillouin-zone norm, with
$\langle\phi_a\phi_b\rangle_{\rm BZ}=\delta_{ab}$.
The $B_1$ harmonics change sign under $p_x\leftrightarrow p_y$
and vanish on the diagonals. Their linear combination can change
the momentum profile of the gap while preserving its $B_1$ symmetry.

\section{Harmonic truncation and convergence}
\label{app:accuracy}

The partial-wave expansion retains the Fourier components with
$|m|,|n|\leq5$ and only the constant interlayer harmonic. In terms of
the independent representatives of Appendix~\ref{app:partial-waves},
this corresponds to $0\leq n\leq m\leq5$. The resulting basis contains
121 real functions: 21 in $A_1$, 10 in $A_2$, 15 in each of $B_1$ and
$B_2$, and 60 in $E$. The gap is expanded in the 15 $B_1$ functions
with $0\leq n<m\leq5$. This truncation concerns the form factors;
the finite interlayer hopping remains in the fermion propagators.

To assess the interaction truncation, we compare
\begin{equation}
  U_{\rm eff}^{(5)}(\mathbf p,\mathbf p')
    =\sum_{a=1}^{121}g_a\phi_a(\mathbf p)\phi_a(\mathbf p')
  \label{eq:app-truncated-interaction}
\end{equation}
with the untruncated static interaction
$U_{\rm eff}(\mathbf p,\mathbf p')=g_1(\mathbf p+\mathbf p')
+g_2(\mathbf p-\mathbf p')$. The reference is evaluated from the
analytic Matsubara sums and Brillouin-zone quadrature, without a
partial-wave fit. The relative root-mean-square error is defined by
\begin{equation}
  \epsilon_2=
  \left[
    \frac{\left\langle|U_{\rm eff}^{(5)}-U_{\rm eff}|^2
          \right\rangle_{\mathbf p,\mathbf p'}}
         {\left\langle|U_{\rm eff}|^2
          \right\rangle_{\mathbf p,\mathbf p'}}
  \right]^{1/2},
  \label{eq:app-interaction-error}
\end{equation}
where the average includes both relative momenta.

For the representative state in Fig.~\ref{fig:gamma1-momentum},
$n=0.85$, $U/t=4$, and $T_c/t\simeq0.193$, the reconstruction gives
$\epsilon_2=2.51\%$ on the $128\times128\times8$ momentum grid.
An independent comparison at 1024 randomly chosen momentum pairs
away from the grid gives $\epsilon_2=2.46\%$. Both comparisons use
the full interaction, including all retained representations, rather
than the $B_1$ gap form factor alone. They quantify the interaction
reconstruction at this state, not a uniform error bound over the
phase diagram or an error estimate for $T_c$.

In an auxiliary convergence test using a quadratic pair dispersion,
increasing the Fourier cutoff from 5 to 10 and repeating the
self-consistent calculation at $U/t=6$ changes $T_c$ by less than
$0.8\%$ for $n=0.85$ and $0.90$. The normalized gap profiles remain
nearly unchanged. These comparisons
test the harmonic cutoff at those states, rather than directly establishing
cutoff convergence for the periodic-dispersion curves.

The susceptibilities and number equation use a $128\times128\times8$
fermion-momentum mesh. The pair-momentum integral is evaluated independently
by Gauss--Legendre quadrature, with a coordinate transformation to resolve
the integrable critical singularity. At representative fixed states,
doubling the quadrature order changes this integral by less than $10^{-9}$
in relative terms.

\section{Frequency expansion of the pair propagator}
\label{app:frequency-expansion}

Including the quadratic frequency term gives
\begin{equation}
  \lambda_{\rm sc}(Q)\simeq
    a_0i\Omega_m+a_1(i\Omega_m)^2-\epsilon_{\mathbf q},
  \qquad \epsilon_{\mathbf q}=a_0\Omega_{\mathbf q}.
  \label{eq:quadratic-frequency-expansion}
\end{equation}
Using the notation of Sec.~II C, the second-order coefficient is
\begin{equation}
  a_1=\boldsymbol\psi_0^{\dagger}\left[
    \frac12\frac{\partial^2\boldsymbol\chi}{\partial(i\Omega_m)^2}
    -\frac{\partial\boldsymbol\chi}{\partial(i\Omega_m)}\,
      \mathbf R\,\frac{\partial\boldsymbol\chi}{\partial(i\Omega_m)}
    \right]\boldsymbol\psi_0.
\end{equation}
The derivatives have the same fixed-state convention as in Sec.~II C.
The second term includes the frequency dependence of the eigenvector.

For $a_0>0$ and $a_1>0$, the critical-connected pole has energy
and inverse residue
\begin{equation}
  \begin{aligned}
    E_{\mathbf q}^{\rm pair}
      &=\frac{-a_0+\sqrt{a_0^2+4a_1\epsilon_{\mathbf q}}}{2a_1},\\
    D_{\mathbf q}&=\sqrt{a_0^2+4a_1\epsilon_{\mathbf q}}.
  \end{aligned}
  \label{eq:critical-pole-energy}
\end{equation}
The thermal pseudogap is
\begin{equation}
  \Delta_{\rm pg}^{2}\simeq
    \int_{[-\pi,\pi]^3}\frac{d^3q}{(2\pi)^3}\,
      \frac{n_B(E_{\mathbf q}^{\rm pair})}{D_{\mathbf q}}.
  \label{eq:self-consistent-gap-closure}
\end{equation}
Only this critical-connected pole is included, rather than both roots
of Eq.~\eqref{eq:quadratic-frequency-expansion}; the zero-temperature
contribution is excluded. For $a_1\to0$, this reduces to
Eq.~\eqref{eq:linear-matrix-gap-closure}.

For the self-consistent normal-state spectra above the transition,
$\mu_{\rm pair}=\lambda_{\rm sc}(0)/a_0<0$ is included in
$\Omega_{\mathbf q}$ and hence in $\epsilon_{\mathbf q}$.
The same thermal closure is solved together with the particle-number
equation and the eigenvector condition for the gap form factor.

\bibliographystyle{apsrev4-2}
\bibliography{references}

@article{Nozieres1985Crossover,
  author = {P. Nozi{\`e}res and S. Schmitt-Rink},
  title = {Bose condensation in an attractive fermion gas: From weak to strong coupling superconductivity},
  journal = {J. Low Temp. Phys.}, volume = {59}, pages = {195--211}, year = {1985},
  doi = {10.1007/BF00683774}
}

@article{Randeria2014Crossover,
  author = {M. Randeria and E. Taylor},
  title = {Crossover from {Bardeen--Cooper--Schrieffer} to {Bose--Einstein} Condensation and the Unitary {Fermi} Gas},
  journal = {Annu. Rev. Condens. Matter Phys.}, volume = {5}, pages = {209--232}, year = {2014},
  doi = {10.1146/annurev-conmatphys-031113-133829}
}

@article{Bednorz1986Discovery,
  author = {J. G. Bednorz and K. A. M{\"u}ller},
  title = {Possible high {$T_c$} superconductivity in the {Ba--La--Cu--O} system},
  journal = {Z. Phys. B},
  volume = {64}, pages = {189--193}, year = {1986},
  doi = {10.1007/BF01303701}
}

@article{Keimer2015QuantumMatter,
  author = {B. Keimer and S. A. Kivelson and M. R. Norman and S. Uchida and J. Zaanen},
  title = {From quantum matter to high-temperature superconductivity in copper oxides},
  journal = {Nature}, volume = {518}, pages = {179--186}, year = {2015},
  doi = {10.1038/nature14165}
}

@article{Tsuei2000Pairing,
  author = {C. C. Tsuei and J. R. Kirtley},
  title = {Pairing symmetry in cuprate superconductors},
  journal = {Rev. Mod. Phys.}, volume = {72}, pages = {969--1016}, year = {2000},
  doi = {10.1103/RevModPhys.72.969}
}

@article{Maier2005Superconductivity,
  author = {T. A. Maier and M. Jarrell and T. C. Schulthess and P. R. C. Kent and J. B. White},
  title = {Systematic Study of {$d$}-Wave Superconductivity in the {2D} Repulsive {Hubbard} Model},
  journal = {Phys. Rev. Lett.}, volume = {95}, pages = {237001}, year = {2005},
  doi = {10.1103/PhysRevLett.95.237001}
}

@article{Timusk1999Pseudogap,
  author = {T. Timusk and B. Statt},
  title = {The pseudogap in high-temperature superconductors: an experimental survey},
  journal = {Rep. Prog. Phys.}, volume = {62}, pages = {61--122}, year = {1999},
  doi = {10.1088/0034-4885/62/1/002}
}

@article{Vilk1997Pseudogap,
  author = {Y. M. Vilk and A.-M. S. Tremblay},
  title = {Non-Perturbative Many-Body Approach to the {Hubbard} Model and Single-Particle Pseudogap},
  journal = {J. Phys. I France}, volume = {7}, pages = {1309--1368}, year = {1997},
  doi = {10.1051/jp1:1997135}
}

@article{Fradkin2015Intertwined,
  author = {E. Fradkin and S. A. Kivelson and J. M. Tranquada},
  title = {Colloquium: Theory of intertwined orders in high temperature superconductors},
  journal = {Rev. Mod. Phys.}, volume = {87}, pages = {457--482}, year = {2015},
  doi = {10.1103/RevModPhys.87.457}
}

@article{Emery1995PhaseFluctuations,
  author = {V. J. Emery and S. A. Kivelson},
  title = {Importance of phase fluctuations in superconductors with small superfluid density},
  journal = {Nature}, volume = {374}, pages = {434--437}, year = {1995},
  doi = {10.1038/374434a0}
}

@article{Corson1999PhaseCoherence,
  author = {J. Corson and R. Mallozzi and J. Orenstein and J. N. Eckstein and I. Bozovic},
  title = {Vanishing of phase coherence in underdoped {$\mathrm{Bi_2Sr_2CaCu_2O_{8+\delta}}$}},
  journal = {Nature}, volume = {398}, pages = {221--223}, year = {1999},
  doi = {10.1038/18402}
}

@article{Wang2006Nernst,
  author = {Y. Wang and L. Li and N. P. Ong},
  title = {Nernst effect in high-{$T_c$} superconductors},
  journal = {Phys. Rev. B}, volume = {73}, pages = {024510}, year = {2006},
  doi = {10.1103/PhysRevB.73.024510}
}

@article{Li2010Diamagnetism,
  author = {L. Li and Y. Wang and S. Komiya and S. Ono and Y. Ando and G. D. Gu and N. P. Ong},
  title = {Diamagnetism and {Cooper} pairing above {$T_c$} in cuprates},
  journal = {Phys. Rev. B}, volume = {81}, pages = {054510}, year = {2010},
  doi = {10.1103/PhysRevB.81.054510}
}

@article{Kondo2011PairFormation,
  author = {T. Kondo and Y. Hamaya and A. D. Palczewski and T. Takeuchi and J. S. Wen
            and Z. J. Xu and G. Gu and J. Schmalian and A. Kaminski},
  title = {Disentangling {Cooper}-pair formation above the transition temperature
           from the pseudogap state in the cuprates},
  journal = {Nat. Phys.}, volume = {7}, pages = {21--25}, year = {2011},
  doi = {10.1038/nphys1851}
}

@article{Rullier2011Fluctuations,
  author = {F. Rullier-Albenque and H. Alloul and G. Rikken},
  title = {High-field studies of superconducting fluctuations in high-{$T_c$} cuprates:
           Evidence for a small gap distinct from the large pseudogap},
  journal = {Phys. Rev. B}, volume = {84}, pages = {014522}, year = {2011},
  doi = {10.1103/PhysRevB.84.014522}
}

@article{Chen1998Pairing,
  author  = {Chen, Qijin and Kosztin, Ioan and Jank{\'o}, Boldizs{\'a}r
             and Levin, K.},
  title   = {Pairing Fluctuation Theory of Superconducting Properties in
             Underdoped to Overdoped Cuprates},
  journal = {Phys. Rev. Lett.},
  volume  = {81},
  pages   = {4708--4711},
  year    = {1998},
  doi     = {10.1103/PhysRevLett.81.4708}
}

@article{Chen1999Lattice,
  author  = {Chen, Qijin and Kosztin, Ioan and Jank{\'o}, Boldizs{\'a}r
             and Levin, K.},
  title   = {Superconducting transitions from the pseudogap state:
             {$d$}-wave symmetry, lattice, and low-dimensional effects},
  journal = {Phys. Rev. B},
  volume  = {59},
  pages   = {7083--7093},
  year    = {1999},
  doi     = {10.1103/PhysRevB.59.7083}
}

@article{Chen2005Crossover,
  author  = {Chen, Qijin and Stajic, Jelena and Tan, Shina and Levin, K.},
  title   = {{BCS}--{BEC} crossover: From high temperature superconductors
             to ultracold superfluids},
  journal = {Phys. Rep.},
  volume  = {412},
  pages   = {1--88},
  year    = {2005},
  doi     = {10.1016/j.physrep.2005.02.005}
}

@article{Chen2016ParticleHole,
  author  = {Chen, Qijin},
  title   = {Effect of the particle-hole channel on {BCS}--{Bose-Einstein}
             condensation crossover in atomic Fermi gases},
  journal = {Sci. Rep.},
  volume  = {6},
  pages   = {25772},
  year    = {2016},
  doi     = {10.1038/srep25772}
}

@article{Scalapino1986SDW,
  author  = {Scalapino, D. J. and Loh, Jr., E. and Hirsch, J. E.},
  title   = {{$d$}-wave pairing near a spin-density-wave instability},
  journal = {Phys. Rev. B},
  volume  = {34},
  pages   = {8190--8192},
  year    = {1986},
  doi     = {10.1103/PhysRevB.34.8190}
}

@article{Scalapino1987FermiSurface,
  author  = {Scalapino, D. J. and Loh, Jr., E. and Hirsch, J. E.},
  title   = {Fermi-surface instabilities and superconducting {$d$}-wave pairing},
  journal = {Phys. Rev. B},
  volume  = {35},
  pages   = {6694--6698},
  year    = {1987},
  doi     = {10.1103/PhysRevB.35.6694}
}

@article{Scalapino2012CommonThread,
  author  = {Scalapino, D. J.},
  title   = {A common thread: The pairing interaction for unconventional superconductors},
  journal = {Rev. Mod. Phys.},
  volume  = {84},
  pages   = {1383--1417},
  year    = {2012},
  doi     = {10.1103/RevModPhys.84.1383}
}

@article{Maier2006PairingStructure,
  author  = {Maier, T. A. and Jarrell, M. S. and Scalapino, D. J.},
  title   = {Structure of the Pairing Interaction in the Two-Dimensional {Hubbard} Model},
  journal = {Phys. Rev. Lett.},
  volume  = {96},
  pages   = {047005},
  year    = {2006},
  doi     = {10.1103/PhysRevLett.96.047005},
  eprint  = {cond-mat/0508361},
  archivePrefix = {arXiv}
}

@article{Hubbard1963Correlations,
  author = {Hubbard, J.},
  title = {Electron correlations in narrow energy bands},
  journal = {Proc. R. Soc. London, Ser. A},
  volume = {276},
  pages = {238--257},
  year = {1963},
  doi = {10.1098/rspa.1963.0204}
}

@article{Anderson1987RVB,
  author = {Anderson, P. W.},
  title = {The Resonating Valence Bond State in {La$_2$CuO$_4$} and Superconductivity},
  journal = {Science},
  volume = {235},
  pages = {1196--1198},
  year = {1987},
  doi = {10.1126/science.235.4793.1196}
}

@article{Lee2006DopedMott,
  author = {Lee, Patrick A. and Nagaosa, Naoto and Wen, Xiao-Gang},
  title = {Doping a Mott insulator: Physics of high-temperature superconductivity},
  journal = {Rev. Mod. Phys.},
  volume = {78},
  pages = {17--85},
  year = {2006},
  doi = {10.1103/RevModPhys.78.17}
}

@article{Arovas2022Hubbard,
  author = {Arovas, Daniel P. and Berg, Erez and Kivelson, Steven A. and Raghu, Srinivas},
  title = {The Hubbard Model},
  journal = {Annu. Rev. Condens. Matter Phys.},
  volume = {13},
  pages = {239--274},
  year = {2022},
  doi = {10.1146/annurev-conmatphys-031620-102024}
}

@article{Moriya1990AFM,
  author = {Moriya, T{\^o}ru and Takahashi, Yoshinori and Ueda, Kazuo},
  title = {Antiferromagnetic Spin Fluctuations and Superconductivity in Two-Dimensional Metals---A Possible Model for High-{$T_c$} Oxides},
  journal = {J. Phys. Soc. Jpn.},
  volume = {59},
  pages = {2905--2915},
  year = {1990},
  doi = {10.1143/JPSJ.59.2905}
}

@article{Gull2013Superconductivity,
  author = {Gull, Emanuel and Parcollet, Olivier and Millis, Andrew J.},
  title = {Superconductivity and the Pseudogap in the Two-Dimensional Hubbard Model},
  journal = {Phys. Rev. Lett.},
  volume = {110},
  pages = {216405},
  year = {2013},
  doi = {10.1103/PhysRevLett.110.216405}
}

@article{Sordi2012StrongCoupling,
  author = {Sordi, G. and S{\'e}mon, P. and Haule, K. and Tremblay, A.-M. S.},
  title = {Strong Coupling Superconductivity, Pseudogap, and Mott Transition},
  journal = {Phys. Rev. Lett.},
  volume = {108},
  pages = {216401},
  year = {2012},
  doi = {10.1103/PhysRevLett.108.216401}
}

@article{Alloul1989NMR,
  author = {Alloul, H. and Ohno, T. and Mendels, P.},
  title = {{$^{89}$Y} NMR evidence for a Fermi-liquid behavior in {YBa$_2$Cu$_3$O$_{6+x}$}},
  journal = {Phys. Rev. Lett.},
  volume = {63},
  pages = {1700--1703},
  year = {1989},
  doi = {10.1103/PhysRevLett.63.1700}
}

@article{Ding1996Pseudogap,
  author = {Ding, H. and Yokoya, T. and Campuzano, J. C. and Takahashi, T. and Randeria, M. and Norman, M. R. and Mochiku, T. and Kadowaki, K. and Giapintzakis, J.},
  title = {Spectroscopic evidence for a pseudogap in the normal state of underdoped high-Tc superconductors},
  journal = {Nature},
  volume = {382},
  pages = {51--54},
  year = {1996},
  doi = {10.1038/382051a0}
}

@article{Loeser1996NormalGap,
  author = {Loeser, A. G. and Shen, Z.-X. and Dessau, D. S. and Marshall, D. S. and Park, C. H. and Fournier, P. and Kapitulnik, A.},
  title = {Excitation Gap in the Normal State of Underdoped {Bi$_2$Sr$_2$CaCu$_2$O$_{8+\delta}$}},
  journal = {Science},
  volume = {273},
  pages = {325--329},
  year = {1996},
  doi = {10.1126/science.273.5273.325}
}

@article{Norman1998FermiArcs,
  author = {Norman, M. R. and Ding, H. and Randeria, M. and Campuzano, J. C. and Yokoya, T. and Takeuchi, T. and Takahashi, T. and Mochiku, T. and Kadowaki, K. and Guptasarma, P. and Hinks, D. G.},
  title = {Destruction of the Fermi surface in underdoped high-Tc superconductors},
  journal = {Nature},
  volume = {392},
  pages = {157--160},
  year = {1998},
  doi = {10.1038/32366}
}

@article{Norman2005FriendFoe,
  author = {Norman, M. R. and Pines, D. and Kallin, C.},
  title = {The pseudogap: friend or foe of high {$T_c$}?},
  journal = {Adv. Phys.},
  volume = {54},
  pages = {715--733},
  year = {2005},
  doi = {10.1080/00018730500459906}
}

@article{Thouless1960Pairing,
  author = {Thouless, David J},
  title = {Perturbation theory in statistical mechanics and the theory of superconductivity},
  journal = {Ann. Phys. (N.Y.)},
  volume = {10},
  pages = {553--588},
  year = {1960},
  doi = {10.1016/0003-4916(60)90122-6}
}

@article{Kadanoff1961Hydrodynamics,
  author = {Kadanoff, Leo P. and Martin, Paul C.},
  title = {Theory of Many-Particle Systems. II. Superconductivity},
  journal = {Phys. Rev.},
  volume = {124},
  pages = {670--697},
  year = {1961},
  doi = {10.1103/PhysRev.124.670}
}

@article{SaDeMelo1993Crossover,
  author = {S{\'a} de Melo, C. A. R. and Randeria, Mohit and Engelbrecht, Jan R.},
  title = {Crossover from BCS to Bose superconductivity: Transition temperature and time-dependent Ginzburg-Landau theory},
  journal = {Phys. Rev. Lett.},
  volume = {71},
  pages = {3202--3205},
  year = {1993},
  doi = {10.1103/PhysRevLett.71.3202}
}

@article{Perali2002Pseudogap,
  author = {Perali, A. and Pieri, P. and Strinati, G. C. and Castellani, C.},
  title = {Pseudogap and spectral function from superconducting fluctuations to the bosonic limit},
  journal = {Phys. Rev. B},
  volume = {66},
  pages = {024510},
  year = {2002},
  doi = {10.1103/PhysRevB.66.024510}
}

@article{Strinati2018Crossover,
  author = {Strinati, Giancarlo Calvanese and Pieri, Pierbiagio and R{\"o}pke, Gerd and Schuck, Peter and Urban, Michael},
  title = {The BCS--BEC crossover: From ultra-cold Fermi gases to nuclear systems},
  journal = {Phys. Rep.},
  volume = {738},
  pages = {1--76},
  year = {2018},
  doi = {10.1016/j.physrep.2018.02.004}
}

@article{Chen2024CrossoverReview,
  author = {Chen, Qijin and Wang, Zhiqiang and Boyack, Rufus and Yang, Shuolong and Levin, K.},
  title = {When superconductivity crosses over: From BCS to BEC},
  journal = {Rev. Mod. Phys.},
  volume = {96},
  pages = {025002},
  year = {2024},
  doi = {10.1103/RevModPhys.96.025002}
}

@article{Heiselberg2000Induced,
  author = {Heiselberg, H. and Pethick, C. J. and Smith, H. and Viverit, L.},
  title = {Influence of Induced Interactions on the Superfluid Transition in Dilute Fermi Gases},
  journal = {Phys. Rev. Lett.},
  volume = {85},
  pages = {2418--2421},
  year = {2000},
  doi = {10.1103/PhysRevLett.85.2418}
}

@article{Wollman1993PhaseTest,
  author = {Wollman, D. A. and Van Harlingen, D. J. and Lee, W. C. and Ginsberg, D. M. and Leggett, A. J.},
  title = {Experimental determination of the superconducting pairing state in YBCO from the phase coherence of YBCO-Pb dc SQUIDs},
  journal = {Phys. Rev. Lett.},
  volume = {71},
  pages = {2134--2137},
  year = {1993},
  doi = {10.1103/PhysRevLett.71.2134}
}

@article{Tsuei1994Tricrystal,
  author = {Tsuei, C. C. and Kirtley, J. R. and Chi, C. C. and Yu-Jahnes, Lock See and Gupta, A. and Shaw, T. and Sun, J. Z. and Ketchen, M. B.},
  title = {Pairing Symmetry and Flux Quantization in a Tricrystal Superconducting Ring of {YBa$_2$Cu$_3$O$_{7-\delta}$}},
  journal = {Phys. Rev. Lett.},
  volume = {73},
  pages = {593--596},
  year = {1994},
  doi = {10.1103/PhysRevLett.73.593}
}

@article{Gorkov1961Induced,
  author = {Gor'kov, L. P. and Melik-Barkhudarov, T. K.},
  title = {Contribution to the Theory of Superfluidity in an Imperfect Fermi Gas},
  journal = {Sov. Phys. JETP},
  volume = {13},
  pages = {1018--1022},
  year = {1961},
  url = {https://jetp.ras.ru/cgi-bin/dn/e_013_05_1018.pdf}
}

@article{Monthoux1991Antiferromagnetic,
  author  = {Monthoux, P. and Balatsky, A. V. and Pines, D.},
  title   = {Toward a theory of high-temperature superconductivity in the
             antiferromagnetically correlated cuprate oxides},
  journal = {Phys. Rev. Lett.},
  volume  = {67},
  pages   = {3448--3451},
  year    = {1991},
  doi     = {10.1103/PhysRevLett.67.3448}
}

@article{Moriya2006SpinFluctuations,
  author  = {Moriya, T{\^o}ru},
  title   = {Developments of the theory of spin fluctuations and
             spin fluctuation-induced superconductivity},
  journal = {Proc. Jpn. Acad., Ser. B},
  volume  = {82},
  pages   = {1--16},
  year    = {2006},
  doi     = {10.2183/pjab.82.1}
}

@article{Mesot1999GapAnisotropy,
  author = {Mesot, J. and Norman, M. R. and Ding, H. and Randeria, M.
            and Campuzano, J. C. and Paramekanti, A. and Fretwell, H. M.
            and Kaminski, A. and Takeuchi, T. and Yokoya, T. and Sato, T.
            and Takahashi, T. and Mochiku, T. and Kadowaki, K.},
  title = {Superconducting Gap Anisotropy and Quasiparticle Interactions:
           A Doping Dependent Photoemission Study},
  journal = {Phys. Rev. Lett.},
  volume = {83},
  pages = {840--843},
  year = {1999},
  doi = {10.1103/PhysRevLett.83.840}
}

@article{Tanaka2006DistinctGaps,
  author = {Tanaka, Kiyohisa and Lee, W. S. and Lu, D. H. and Fujimori, A.
            and Fujii, T. and Risdiana and Terasaki, I. and Scalapino, D. J.
            and Devereaux, T. P. and Hussain, Z. and Shen, Z.-X.},
  title = {Distinct Fermi-Momentum-Dependent Energy Gaps in Deeply
           Underdoped {Bi2212}},
  journal = {Science},
  volume = {314},
  pages = {1910--1913},
  year = {2006},
  doi = {10.1126/science.1133411}
}

@article{Parker2007HigherHarmonics,
  author = {Parker, David and Haas, Stephan and Balatsky, Alexander V.},
  title = {Generalized cuprate gap symmetry and higher {$d$}-wave harmonics:
           Effects of correlation length, doping, temperature, and impurity scattering},
  journal = {Phys. Rev. B},
  volume = {76},
  pages = {104503},
  year = {2007},
  doi = {10.1103/PhysRevB.76.104503}
}

@article{Parker2008HigherHarmonics,
  author = {Parker, David and Balatsky, Alexander V.},
  title = {Quantitative evidence for spin-fluctuation-mediated higher-harmonic
           {$d$}-wave components: Hole- and electron-doped cuprates},
  journal = {Phys. Rev. B},
  volume = {78},
  pages = {214502},
  year = {2008},
  doi = {10.1103/PhysRevB.78.214502}
}

@article{Bickers1989Conserving,
  author  = {Bickers, N. E. and Scalapino, D. J. and White, S. R.},
  title   = {Conserving Approximations for Strongly Correlated Electron
             Systems: {Bethe--Salpeter} Equation and Dynamics for the
             Two-Dimensional {Hubbard} Model},
  journal = {Phys. Rev. Lett.},
  volume  = {62},
  pages   = {961--964},
  year    = {1989},
  doi     = {10.1103/PhysRevLett.62.961}
}

@article{Bickers1989Formalism,
  author  = {Bickers, N. E. and Scalapino, D. J.},
  title   = {Conserving approximations for strongly fluctuating electron
             systems. {I}. Formalism and calculational approach},
  journal = {Ann. Phys. (N.Y.)},
  volume  = {193},
  pages   = {206--251},
  year    = {1989},
  doi     = {10.1016/0003-4916(89)90359-X}
}

@article{Yanase2001Pseudogap,
  author  = {Yanase, Youichi and Yamada, Kosaku},
  title   = {Pseudogap Phenomena and Superconducting Fluctuations
             in {Hubbard} Model for High-{$T_{\mathrm{c}}$} Cuprates},
  journal = {J. Phys. Soc. Jpn.},
  volume  = {70},
  number  = {6},
  pages   = {1659--1680},
  year    = {2001},
  doi     = {10.1143/JPSJ.70.1659},
  eprint  = {cond-mat/0103214},
  archivePrefix = {arXiv}
}
\end{document}